\pdfoutput=1
\documentclass[letterpaper]{article}
\usepackage[preprint]{aaai2027}
\usepackage[hyphens]{url}
\usepackage{graphicx}
\usepackage{natbib}
\usepackage{caption}
\usepackage{booktabs}
\usepackage{amsmath,amssymb}
\usepackage{array,tabularx}
\newcolumntype{Y}{>{\raggedright\arraybackslash}X}

\newcommand{\ours}{\textsc{DualQuanta}}
\newcommand{\lin}{\mathrm{lin}}

\newcommand{\up}{\uparrow}
\newcommand{\down}{\downarrow}
\newcommand{\Dal}{D_{\mathrm{align}}}

\newcommand{\appref}[1]{Appendix~\ref{#1}}
\newcommand{\appnum}[1]{\ref{#1}}
\newcommand{\mtab}[1]{Table~\ref{#1}}
\newcommand{\mtabshort}[1]{Table~\ref{#1}}
\newcommand{\mfig}[1]{Fig.~\ref{#1}}
\newcommand{\extversionnote}{}

\title{Where Displacement Evidence Survives: Photon-Limited Alignment in Few-Bit Quanta Video Restoration}
\author{Samuel Shi Jie Then\textsuperscript{\rm 1,2},
Li Shen\textsuperscript{\rm 1},
Feng Zhang\textsuperscript{\rm 1},
Hirotaka Shinozaki\textsuperscript{\rm 1}
}
\affiliations{
\textsuperscript{\rm 1}Pentas Vision Pte. Ltd., Singapore\\
\textsuperscript{\rm 2}National University of Singapore, Singapore\\
samuel.then@u.nus.edu, \{li.shen, frank.zhang, hirotaka.shinozaki\}@sony.com
}

\begin{document}
\maketitle

\begin{abstract}
Single-photon sensors enable low-light video sensing without conventional read-noise accumulation, but reconstructing quanta video requires temporal alignment from measurements with uneven displacement evidence. Under an accumulated-Bernoulli measurement model, we derive a
Cram\'er--Rao bound on normal displacement variance and use its squared-SNR form to define an alignment detectability diagnostic. We connect this analysis to learned restoration: in photon-starved simulations
with seven sub-exposures and $3.25$ photons per pixel per frame,
reconstruction-trained deformable offsets track alignment detectability
(Spearman $\rho=0.48$, versus $0.00$ for a spatially shuffled control). Contrast and displacement together account for most of this tracking, with the
bound's photon term further concentrating offsets in the highest-detectability
regions. We also formulate a heuristic variance--coherence model motivating intermediate-scale alignment. Empirically, intermediate feature-map resolutions ($4$--$8\times$ downsampling) show the strongest offset concentration in high-detectability regions. With a single deformable stage at $8\times$ downsampling, our compact restorer achieves $37.14$\,dB on I2-2000FPS and $36.89$\,dB zero-shot on X4K1000FPS, using $30\times$ fewer parameters and $248\times$ fewer FLOPs than protocol-matched QUIVER. Flow-guided variants show no consistent improvement over the best direct aligner despite higher FLOPs. Finally, adding an RGGB filter
to SPAD reduces achromatic PSNR by $1.76$\,dB at matched exposure.
To preserve structural detail for color sensing, pairing a broadband SPAD with
a full-flux CMOS color guide in simulation improves PSNR, SSIM, and
LPIPS over RGGB-SPAD ($34.33$ vs.\ $33.72$\,dB, $0.911$ vs.\ $0.868$, and
$0.190$ vs.\ $0.244$).
\end{abstract}

\begin{links}
    \link{Code}{https://github.com/samuelthen/DualQuanta}
\end{links}

\section{Introduction}

Few-bit quanta video distributes a limited photon budget across rapid
measurements, preserving temporal detail at the cost of severe shot noise and
coarse quantization. Single-photon avalanche diode (SPAD) and other quanta image sensors (QIS) operate in this regime with
negligible conventional read-noise accumulation~\cite{ma2017photon,morimoto2020spad}. Temporal fusion is therefore essential,
but alignment involves two distinct questions: \emph{local observability} asks
whether measurements at a location constrain motion, while \emph{support} asks
how broadly weak evidence can be pooled before incompatible motions are mixed.

QBP and Eulerian Single-Photon Vision expose this tension: fine support
preserves local motion variation but can be photon starved, whereas coarse
aggregation stabilizes evidence but can mix distinct motions~\cite{ma2020qbp,gupta2023eulerian}. Learned restorers respond with
increasingly complex motion machinery, from flow-guided recurrence to unrolled
diffusion and generative latent fusion~\cite{chennuri2024quiver,chennuri2025qudi}. Yet correspondence
design remains largely empirical: it is unclear where few-bit measurements
support motion, what aggregation scale is justified, or whether dense flow is
a useful intermediate representation.

\begin{figure}[t]
\centering
\includegraphics[width=\columnwidth]{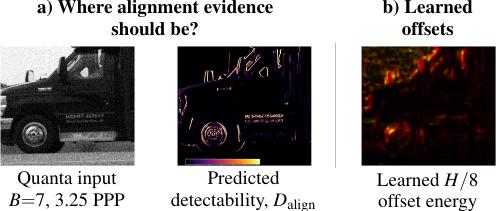}
\caption{From photon information to learned alignment.
(a) The offline $\Dal$ map combines clean-scene photon gradients with
reference normal displacement from clean-input RAFT.
(b) Reconstruction-trained DCN offsets concentrate in high-detectability
regions, with strongest enrichment at intermediate alignment resolutions ($H/8$).}
\label{fig:overview}
\end{figure}

We characterize \emph{local} normal-displacement evidence under few-bit
photon counting and investigate its relationship to learned alignment.
Under an accumulated-Bernoulli model, we propagate Binomial Fisher
information through brightness constancy to obtain a normal-displacement bound that separates aperture geometry from the finite-$B$
photon factor $\kappa(\lambda,B)=\lambda^2/[B(e^{\lambda/B}-1)]$. Their product
defines an offline, reference-conditioned $\Dal$
(Fig.~\ref{fig:overview}a). Joint shift--gain likelihood estimation validates the finite-$B$ precision
prediction. A separate heuristic variance--coherence model motivates
intermediate spatial support.

We investigate these consequences using a compact NAFNet restorer with one
center-referenced deformable alignment stage, implemented as a modulated
deformable convolution (DCN)~\cite{chen2022nafnet,zhu2019dcnv2}.
We denote by $H/s$ the feature-map resolution at which alignment is
performed, corresponding to a spatial downsampling factor of $s$
relative to the input. This pyramid resolution provides an operational
proxy for alignment support, and offsets are trained only through
reconstruction. Reconstruction quality and learned-offset allocation
identify an empirical $H/4$--$H/8$ bracket (Fig.~\ref{fig:overview}b) that
persists under a reduced
photon budget and in an independently trained RGGB-SPAD pathway. A
single intermediate-resolution stage captures most of the multiscale
alignment gain at substantially lower computational cost. Matched SPyNet
and RAFT-small pathways~\cite{ranjan2017spynet,teed2020raft} evaluate
dense flow estimated from photon-limited observations alongside direct
deformable alignment.

We also examine sensing allocation as an RGGB filter attenuates and spatially
subsamples achromatic measurements. We therefore keep broadband SPAD acquisition, which retains finer structure, and complement it with a lower-rate RGGB-CMOS guide that supplies color. We evaluate
this division of roles in a simulated two-sensor system, \ours{}, alongside
a matched-exposure SPAD-only comparison. A released gQIR checkpoint~\cite{gqir2026} provides a separate generative-prior diagnostic. \extversionnote

Our contributions are:
\begin{itemize}
    \item \textbf{Measurement information.}
    We derive and validate a finite-$B$ local normal-displacement bound
    that separates aperture geometry from photon information and defines
    the detectability diagnostic $\Dal$.

    \item \textbf{Computational allocation.}
    Learned-offset analysis and reconstruction experiments identify
    an empirical $H/4$--$H/8$ alignment-placement range.
    A single deformable stage captures most multiscale alignment
    gain, while flow guidance offers no consistent improvement
    over the best direct aligner despite higher FLOPs.

    \item \textbf{Sensor allocation.}
    We compare broadband and RGGB-SPAD sensing at matched SPAD exposure,
    then evaluate an additional CMOS color guide in a simulated
    heterogeneous system with full-system complexity accounting.
\end{itemize}

\section{Related Work}

\paragraph{Quanta reconstruction and motion support.}

QBP uses temporal blocks and spatial patches to balance photon
support against motion coherence~\cite{ma2020qbp}.
Panoramas from Photons faces the temporal counterpart of this trade-off, refining motion iteratively while aggregating binary frames~\cite{jungerman2023panoramas},
and bit2bit performs Bernoulli-aware self-supervised reconstruction of 1-bit
quanta video~\cite{liu2024bit2bit}.
Learned QIS restoration also treats registration as a
prerequisite to denoising~\cite{chi2020dynamic}. QUIVER transfers this
principle to an end-to-end flow-guided recurrent architecture~\cite{chennuri2024quiver};
Quanta Diffusion introduces time-conditioned unrolled denoising~\cite{chennuri2025qudi}; and gQIR combines generative priors with latent burst
fusion while reporting NAFNet as a strong distortion-oriented baseline~\cite{gqir2026,chen2022nafnet}. We study which correspondences and
support scales are justified by the underlying measurements.

\paragraph{Motion information and learned alignment.}
Registration bounds have been developed for Gaussian and multi-image models~\cite{robinson2004fundamental,yetik2006performance,
aguerrebere2016fundamental}, while single-photon Fisher analyses address
intensity, thresholding, depth, and tracking~\cite{yang2012bits,fossum2013modeling,elgendy2018threshold,
scholes2023fundamental}. Eulerian
Single-Photon Vision extracts motion directly from binary photon volumes using
velocity-tuned filters and reliability weighting~\cite{gupta2023eulerian}.
Video restoration commonly uses optical flow~\cite{horn1981determining,lucas1981iterative,ranjan2017spynet,
sun2018pwcnet,teed2020raft} or deformable sampling~\cite{dai2017deformable,zhu2019dcnv2,wang2019edvr,tian2020tdan,
chan2021basicvsr,chan2022basicvsrpp}; \citet{chan2021understanding} relate the
two by decomposing deformable alignment into warping and convolution and
attribute its advantage to offset diversity. We compare these representations
under one compact backbone and acquisition protocol.

\paragraph{Heterogeneous photon sensing.}
Color QIS reconstruction, color--monochrome pairs, and CMOS--single-photon
fusion exploit complementary spectral sensitivity~\cite{gnanasambandam2019colorqis,ma2023seeingcolor,jeon2016monostereo,
guo2020dualcam,liu2022spcguided,suonsivu2026fusion}. Our sensor-allocation study
preserves achromatic structure in a broadband SPAD channel while assigning
color estimation to a CMOS guide.

\section{Motion Observability under Few-Bit Sensing}
\label{sec:method}

\subsection{Accumulated-Bernoulli Measurement}
\label{sec:formation}
Let $x_t\in[0,1]^{H\times W\times3}$ be a gamma-2.2 RGB sequence,
with $x_t^{\lin}=x_t^{2.2}$. Define achromatic intensity
$S_t=R_t^{\lin}+G_t^{\lin}+B_t^{\lin}$ and chromaticity
$q_t=x_t^{\lin}/(S_t+\epsilon)$. For a $T_b$-frame burst
$\mathcal B_t$, let $\bar\lambda_{\mathrm{frame}}$ denote the target mean
exposure in photons per pixel per frame. We choose the burst-shared gain as
$\alpha_t=\bar{\lambda}_{\mathrm{frame}}\big/\left(T_b^{-1}\sum_{\tau\in\mathcal{B}_t}\mathbb{E}_{\mathbf{x}}[S_\tau]\right)$
and define the exposure-matched photon-domain target
$\lambda_\tau=S_\tau^{\mathrm{phot}}=\alpha_tS_\tau$. This preserves relative
brightness within the burst while fixing its mean exposure. Accumulating $B$
binary sub-exposures gives
\begin{equation}
C_\tau^{\mathrm{mono}}\sim
\mathrm{Binomial}\!\left(B,1-e^{-\lambda_\tau/B}\right).
\label{eq:mono_spad}
\end{equation}
The network receives the count scaled to $[0,1]$; this deterministic
normalization is omitted from the likelihood notation.
Writing $\mu_\tau=\lambda_\tau/B$, $B=1$ is Bernoulli and $B=7$ gives eight
levels, or a 3-bit frame~\cite{yang2012bits,fossum2013modeling,
chan2016transform}. Experiments use $T_b=11$, $B=7$, and $3.25$ photons per
pixel per frame unless stated, matching QUIVER's nominal input and
exposure~\cite{chennuri2024quiver} while replacing its Poisson--Gaussian
simulator with Eq.~\ref{eq:mono_spad}. gQIR also averages seven
Bernoulli detections, and its published gain parameterizes each binary
realization; this work uses the accumulated-frame mean~\cite{gqir2026}.
\appref{sec:supp_flux} reconciles these exposure conventions and the
resulting zero-shot checkpoint transfer. The sensing study simulates an RGGB-SPAD baseline and a synchronized,
co-registered broadband-SPAD/RGGB-CMOS pair with calibrated radiometry and
independent sensor noise.

\subsection{Local Normal-Displacement Information}
\label{sec:ceiling}
For $C\sim\mathrm{Binomial}(B,1-e^{-\lambda/B})$, the intensity Fisher
information is $I_\lambda(\lambda)=[B(e^{\lambda/B}-1)]^{-1}$, which
approaches $1/\lambda$ as $B\rightarrow\infty$. Under a small local
translation $\mathbf d$ and brightness constancy,
$\partial\lambda_{\mathbf d}/\partial\mathbf d=-\nabla\lambda$, so the chain
rule gives
$\mathbf J_{\mathbf d}=I_\lambda(\lambda)\nabla\lambda\nabla\lambda^\top$.
This rank-one matrix constrains only displacement along the local
gradient---the photon-limited aperture problem~\cite{horn1981determining,lucas1981iterative}. With
$\mathbf n=\nabla\lambda/\|\nabla\lambda\|$,
$d_n=\mathbf n^\top\mathbf d$, and relative contrast
$c=\|\nabla\lambda\|/\lambda$, the Cram\'er--Rao
inequality~\cite{kay1993estimation} gives
\begin{equation}
\boxed{\begin{aligned}
\frac{d_n^2}{\mathrm{Var}(\hat d_n)}
&\le \Dal=(c d_n)^2\kappa(\lambda,B),\\
\kappa(\lambda,B)
&=\frac{\lambda^2}{B(e^{\lambda/B}-1)}.
\end{aligned}}
\label{eq:detectability}
\end{equation}
We call $\Dal$ \emph{alignment detectability}. Under the stated assumptions, it
upper-bounds the squared signal-to-noise ratio of unbiased local
normal-displacement estimation and separates aperture geometry from the
measurement-specific photon factor. Writing $x=\lambda/B$ gives
$\kappa=Bx^2/(e^x-1)$: it approaches
$\lambda$ at low occupancy, peaks at $x\approx1.5936$, and decays under binary
saturation. At $(\lambda,B)=(3.25,7)$, $\kappa\approx2.55$; at
$(\lambda,B)=(1,7)$, $\kappa\approx0.93$.
\appref{sec:supp_kappa} derives the peak and limiting regimes of $\kappa$
and the corresponding unit-SNR indicators. Because the information matrix is rank one, $\Dal$ measures local
normal-displacement evidence rather than full two-dimensional motion
observability.

Equation~\ref{eq:detectability} becomes a spatial diagnostic once a reference
displacement is supplied. For offline analysis, a clean-input RAFT model
provides the reference displacement used to construct $d_n$, while the
restoration model is trained and deployed exclusively from quanta measurements.

\subsection{Identifiable Joint Shift--Gain Validation}
\label{sec:finiteb_validation}
We validate absolute precision on an asymmetric 16-pixel profile
$\lambda_i(d,a)=a f(x_i-d)$ whose translation cannot be absorbed by unknown
global gain. A fixed-domain maximum-likelihood estimator jointly recovers
$\theta=(d,\log a)$ over five fluxes, three shifts, and $10{,}000$ trials per
condition. The nuisance-aware finite-$B$ bound and a Poisson control appear in \appref{sec:supp_nuisance}.

\begin{figure}[t]
\centering
\includegraphics[width=0.95\columnwidth]{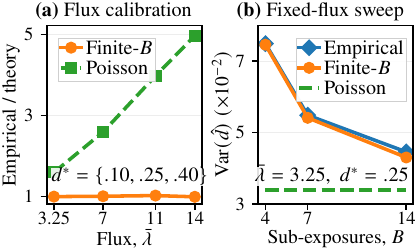}
\caption{Identifiable finite-$B$ displacement validation.
(a) Empirical variance follows the nuisance-adjusted finite-$B$
Cram\'er--Rao bound over the valid $B=7$ flux range, while the Poisson bound
becomes optimistic. (b) At fixed flux and shift, the finite-$B$
prediction follows changes over $B\in\{4,7,14\}$; the Poisson prediction is
constant.}
\label{fig:finiteb_validation}
\end{figure}

Across 12 valid conditions, empirical/exact variance ratios are
$0.987$--$1.039$, whereas empirical/Poisson ratios reach $1.58$--$4.98$
(Fig.~\ref{fig:finiteb_validation}a).
Changing $B$ follows the exact prediction within $3.7\%$
(Fig.~\ref{fig:finiteb_validation}b), and fitting a
misspecified Poisson likelihood raises displacement MSE by $1.6$--$11.0\%$.
The experiment validates finite-$B$ precision; network behavior is tested
separately through restoration and learned offsets.

\subsection{From Observability to Alignment Support}
\label{sec:support}
For an $\ell\times\ell$ window sharing one scalar normal displacement,
approximately constant $\kappa$, mean squared relative contrast
$\langle c^2\rangle$, and conditionally independent measurements give
$\mathrm{Var}(\hat d_n)\gtrsim
[\kappa\langle c^2\rangle\ell^2]^{-1}$. Larger support lowers variance but
increasingly crosses motion boundaries. We model the local trade-off as
\begin{equation}
\widetilde{\mathcal R}(\ell)=
\frac{1}{\kappa\langle c^2\rangle\ell^2}
+\eta\left(\frac{\ell}{L}\right)^2,
\qquad
\ell^\star=
\left[\frac{L^2}{\eta\kappa\langle c^2\rangle}\right]^{1/4},
\label{eq:risk_proxy}
\end{equation}
where $L$ is a motion-coherence length and $\eta$ is scene dependent. A related
reliability--localization trade-off was observed with phase-based
filters on real SPAD video~\cite{gupta2023eulerian}. Fine
support is dominated by estimation variance, whereas coarse support
increasingly mixes motions. Because
$\ell^\star\propto\kappa^{-1/4}$, preferred support varies slowly with photon
information: a $3.25\times$ reduction in flux lowers $\kappa$ from $2.55$ to
$0.93$ and predicts only
$(2.55/0.93)^{1/4}\approx1.29\times$ coarsening, roughly one-third of a
pyramid octave. 
The predicted support shift is small relative to the
factor-of-two spacing of the feature pyramid, motivating
an empirical comparison of intermediate alignment scales.

\paragraph{Implication 1: evidence-selective alignment at intermediate support.}
High-$\Dal$ regions provide stronger alignment evidence, while
intermediate feature resolutions balance spatial precision and
contextual support. This motivates evaluating learned deformable alignment through offset analysis, scale sweeps, and
flow-guided comparisons.

\subsection{Broadband and Color-Filtered Sensing}
Consider a color filter with transmission $\rho$. Its attenuation maps
$\lambda\mapsto\rho\lambda$, giving
\begin{equation}
\frac{\Dal^{\mathrm{color}}}{\Dal^{\mathrm{mono}}}
=\rho^2\frac{e^{\lambda/B}-1}{e^{\rho\lambda/B}-1}
\xrightarrow{\lambda\ll B}\rho.
\label{eq:cfa_ratio}
\end{equation}
Thus, in the low-occupancy regime, spectral attenuation retains approximately
a fraction $\rho$ of the achromatic displacement information available to a
broadband detector. Bayer sampling also spatially subsamples this evidence, and
demosaicking places more of the missing structure under the reconstruction
prior~\cite{gharbi2016demosaic}. At higher occupancy,
attenuation can delay binary saturation, so the comparison remains exposure
dependent. Equation~\ref{eq:cfa_ratio} predicts the direction of the local
information change; the sensing experiments measure the combined end-system
effect of attenuation, subsampling, demosaicking, and reconstruction.

\paragraph{Implication 2: preserve broadband achromatic evidence.}
Because an RGGB filter both attenuates and subsamples achromatic evidence, we assign high-rate structure to a broadband SPAD burst and color to a lower-rate CMOS guide.

\paragraph{Implication 3: an intermediate color-guide window.}
Increasing guide exposure $T_c$ reduces photon noise, but increases motion smear and chromaticity mixing. The conceptual risk
$\mathcal R_{\mathrm{shot}}+\mathcal R_{\mathrm{read}}+
\mathcal R_{\mathrm{smear}}$ therefore predicts an interior guide-window
region. We evaluate both sensing predictions under the controlled acquisition
protocol below.

\section{Alignment Placement and Sensing Design}

\label{sec:model}

\subsection{Single-Stage Deformable Alignment}
We use an NAFNet backbone~\cite{chen2022nafnet}
and a single DCNv2 stage~\cite{zhu2019dcnv2} to study measurement-informed
alignment placement (\appref{sec:supp_protocol} diagrams both pipelines). The compact
U-Net has 32 base channels with two blocks per scale and encodes an 11-frame
burst. At one resolution
$H/s\times W/s$, paired center and neighboring features predict
center-referenced offsets and modulation weights for DCN:
$(\Delta_{t\rightarrow c}^s,m_{t\rightarrow c}^s)
=G_s([F_t^s,F_c^s])$; the aligned feature is
$\widetilde F_t^s=\mathrm{DCN}
(F_t^s;\Delta_{t\rightarrow c}^s,m_{t\rightarrow c}^s)$.
Here $F_t^s$ denotes the encoded feature and $G_s$ the offset-and-mask
predictor. Aligned neighbors are fused with the center feature before decoding.
Every scale variant retains the same burst, supervision, backbone width,
schedule, and one-stage design. This isolates the effect of module placement
within the tested architecture. Offsets receive no flow supervision.
The center-frame photon-domain output is trained against
$S_{\mathrm{ctr}}^{\mathrm{phot}}$ with
$\mathcal L_{\mathrm{rec}}=\mathcal L_{\mathrm{Charb}}
+0.1\mathcal L_{\nabla}$, using the Charbonnier
penalty~\cite{charbonnier1994two} and a gradient term.

\subsection{Explicit-Flow Alternatives}
We evaluate flow-guided deformable alignment using SPyNet
at $H/2$, matching the resolution of the direct DCN baseline.
Quanta frames are pre-denoised before estimating
center-referenced flow~\cite{ranjan2017spynet}, which guides
the deformable offsets through a learned residual:
\begin{equation}
\Delta_{t\rightarrow c}^s=\Pi_s(\mathbf{u}_{t\rightarrow c})+r_{t\rightarrow c}^s,
\end{equation}
where $\Pi_s$ resizes flow and scales its coordinates to the
sampling grid. RAFT-small, RAFT-small without pre-denoising,
and clean-input RAFT provide additional controls.

\subsection{Broadband--Color Hardware Co-Design}
Having fixed the $H/8$ alignment architecture, we use its broadband intensity
estimate as the structural channel of a heterogeneous sensing system. The
hardware design follows Eq.~\ref{eq:cfa_ratio}: the high-rate SPAD measures
achromatic detail without a color filter, while a synchronized RGGB-CMOS guide
measures color over an adjustable integration window $T_c$. 
For each $T_c$, we retrain the chromaticity network using
the corresponding CMOS measurements to evaluate the trade-off
between shot/read noise and motion smear.

\ours{} freezes the $H/8$ intensity model to estimate
$\hat S^{\mathrm{phot}}$ from the monochrome SPAD burst. A second
NAFNet-shaped network combines this estimate with a packed RGGB-CMOS guide and
predicts chromaticity logits; softmax maps them to $\hat q\in\Delta^2$. It forms
$\hat X_{\mathrm{phot}}=\hat S^{\mathrm{phot}}\hat q$ and returns
$\hat x_{\mathrm{RGB}}^{\lin}
=\mathrm{clip}(\hat X_{\mathrm{phot}}/\alpha_t,0,1)$.
While the intensity model remains frozen, the photon-domain color output is
trained against $X_{\mathrm{phot}}=\alpha_t x_{\mathrm{ctr}}^{\lin}$ with a
Charbonnier loss. \appref{sec:supp_direct_rgb} reports a direct RGB-output control.

\section{Experiments}
\label{sec:experiments}

\subsection{Protocol}
Experiments use I2-2000FPS~\cite{chennuri2024quiver} and zero-shot
X4K1000FPS~\cite{sim2021xvfi}. The principal setting is $T_b=11$, $B=7$,
$3.25$ photons per pixel per frame, and $\gamma=2.2$. 
The CMOS guide uses $2$\,e$^-$ read noise and an 8-bit ADC,
integrating scene light over $T_c$ SPAD-frame intervals
(\appref{sec:supp_cmos_protocol}). We simulate a dual-aperture system
in which the broadband SPAD and RGGB-CMOS receive light
independently. For each simulated burst, we compute an exposure gain from
the mean clean achromatic intensity to match the target
photon budget, and apply the same gain to the reconstruction targets.

Compact models train for 100 epochs on one RTX 4090 with batch size 4,
$256\times256$ crops, AdamW, and cosine decay from $2\times10^{-4}$ to
$10^{-6}$; X4K evaluation uses
$1024\times1024$ tiles without fine-tuning. We retrain the original 156.75M-parameter QUIVER for $400{,}000$
updates over 200 epochs with batch size 1, $128\times128$ crops, and
learning-rate decay from $3\times10^{-5}$ to $10^{-6}$ under the matched
forward model and target; its epoch-averaged training loss stabilizes near
$0.062$. Under this protocol QUIVER reaches $30.68/24.72$\,dB, \emph{above}
its published $26.21/21.87$\,dB, because the photon-domain target removes a
per-scene output-scale ambiguity present in the original protocol (\appref{sec:supp_exposure_identifiability}). Table~\ref{tab:stage1} is therefore a within-protocol
comparison, and its larger architecture keeps a separate optimization
schedule. Every compact row in Table~\ref{tab:stage1} exceeds the retrained
QUIVER reference in PSNR.

Predictions are returned to scene scale and scored in gamma-encoded space.
We report PSNR, SSIM~\cite{wang2004ssim}, and LPIPS~\cite{zhang2018lpips};
\appref{sec:supp_stats_notes} specifies window aggregation and exposure inversion. Bracketed
ranges are paired 95\% scene-bootstrap intervals over 31 scenes with 20,000
resamples. Scale variants and SPyNet are retrained with a second seed.

\subsection{Reconstruction Quality, Efficiency, and Support}
\label{sec:recon}

\begin{table}[t]
\centering

\begingroup
\small
\setlength{\tabcolsep}{1.4pt}

\begin{tabular}{@{}l r cc cc@{}}
\toprule
& & \multicolumn{2}{c}{\textbf{I2-2000FPS}}
& \multicolumn{2}{c}{\textbf{X4K}$^{\ast}$}\\
\cmidrule(lr){3-4}
\cmidrule(lr){5-6}
Method & Params/FLOPs & PSNR & SSIM & PSNR & SSIM\\
\midrule

\multicolumn{6}{@{}l}{\emph{Protocol-matched references}}\\
QUIVER$^{\dagger}$
    & 156.75/5556 & 30.68 & 0.895 & 24.72 & 0.888\\
Clean RAFT $+$ DCN$^{\ddagger}$
    & --          & 38.72 & 0.941 & 39.13 & 0.956\\

\midrule
\multicolumn{6}{@{}l}{\emph{Matched baselines}}\\
NAFNet ($T_b{=}1$)
    & 4.28/3.6  & 35.28 & 0.886 & 35.17 & 0.908\\
No alignment
    & 4.29/6.3  & 36.53 & 0.918 & 36.07 & 0.919\\
SPyNet $+$ DCN ($H/2$)
     & 4.67/34.4 & 37.14 & 0.926 & 36.84 & 0.928\\

\midrule
\multicolumn{6}{@{}l}{\emph{Direct deformable alignment at $H/s$}}\\
DCN at $H/2$
    & 4.38/19.5 & 36.88 & 0.922 & 36.54 & 0.923\\
DCN at $H/4$
    & 4.56/19.8 & 37.10 & 0.925 & 36.63 & 0.926\\
DCN at $H/8$ (default)
    & 5.15/22.4 & 37.14 & 0.924 & 36.89 & 0.929\\
DCN at $H/16$
    & 7.28/26.2 & 36.54 & 0.910 & 36.50 & 0.923\\

\midrule
\multicolumn{6}{@{}l}{\emph{Repeated multiscale alignment}}\\
$H/2{+}H/4{+}H/8$
    & 5.53/44.2
    & \textbf{37.34} & \textbf{0.927}
    & \textbf{37.03} & \textbf{0.931}\\
\bottomrule
\end{tabular}

\par\smallskip
\parbox{\linewidth}{%
\small
\textit{Notes.}
All multiframe methods use 11 frames and share the I2 split, $B{=}7$,
the 3.25-PPP forward model, photon-domain target, and evaluator.
$^{\ast}$ Zero-shot evaluation.
$^{\dagger}$ QUIVER retrained under the matched protocol.
$^{\ddagger}$ Clean-frame informative-observation reference; excluded from
deployable-method comparisons.
DCN at $H/s$ denotes one deformable alignment stage at resolution $H/s$.
}

\endgroup

\caption{Controlled comparison of reconstruction and alignment methods.
Parameters are reported in millions and computation in GFLOPs at
$256\times256$. SPyNet + DCN aligns
at $H/2$. Bold values indicate the best result; $H/8$ is the selected direct-alignment configuration.}
\label{tab:stage1}
\end{table}

\begin{figure}[t]
\centering
\includegraphics[width=0.95\columnwidth]{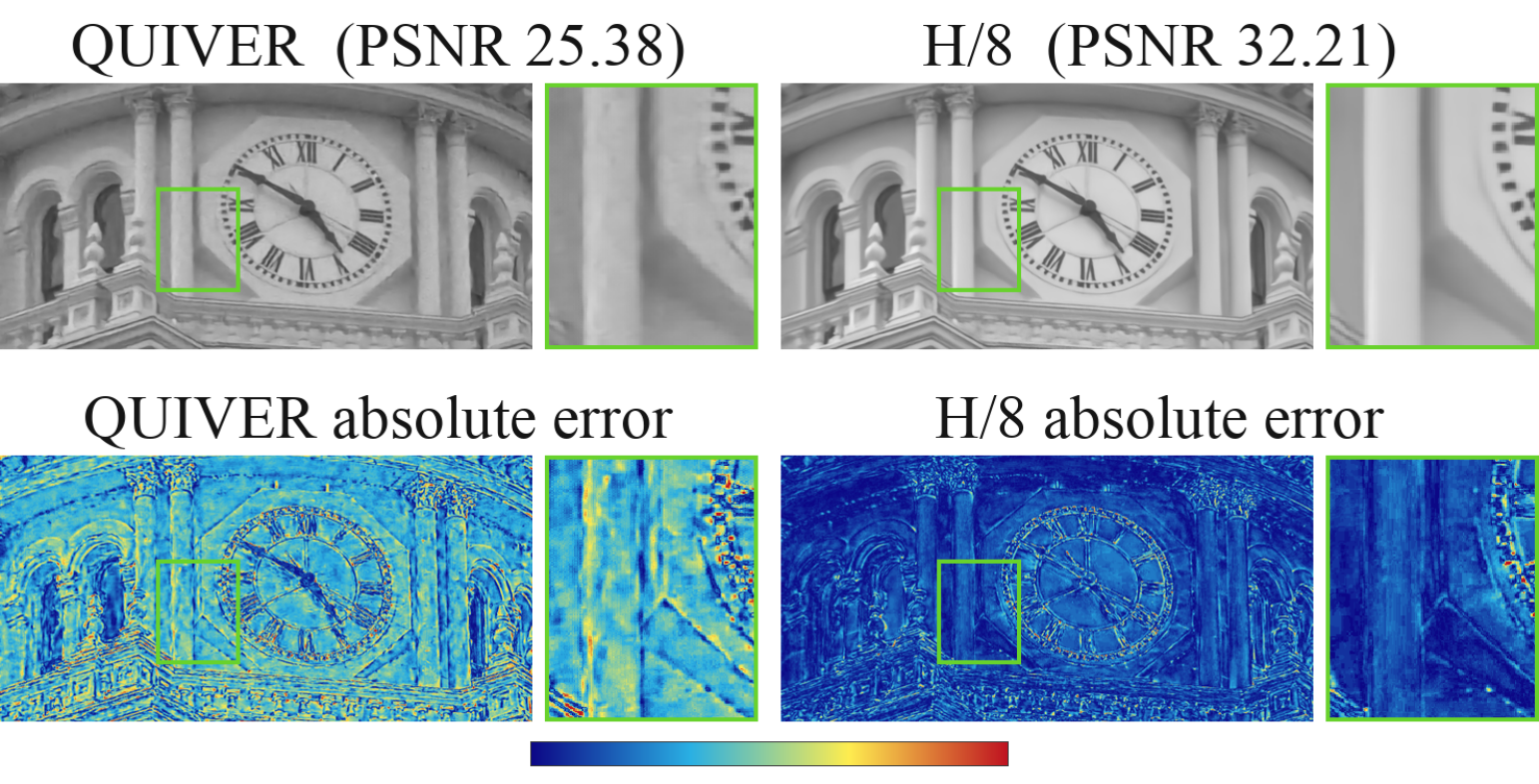}
\caption{Failure mode of recurrent multiscale alignment.
Under the matched forward model, QUIVER produces low-frequency blotches and
directional smearing on high-contrast structure, visible in the absolute-error
maps; the compact $H/8$ model does not. Similar blurring appears in QUIVER's original qualitative results and in the
independent QUIVER reimplementation reported by gQIR~\cite{chennuri2024quiver,gqir2026}, suggesting the behavior is not specific to our retraining.}
\label{fig:quiver_qualitative}
\end{figure}

The $H/8$ model reaches $37.14$\,dB in-domain and $36.89$\,dB zero-shot
with 5.15M parameters and 22.4 GFLOPs. The cascade ($H/2{+}H/4{+}H/8$) reaches $37.34/37.03$\,dB
at 44.2 GFLOPs, so one stage retains $75\%$ of its in-domain and $85\%$ of its
zero-shot gain at half the computation. Nested baselines locate the
$6.46$\,dB difference from the retrained QUIVER reference: $4.60$\,dB from the
compact single-frame backbone, $1.25$\,dB from unaligned temporal fusion, and
$0.61$\,dB from $H/8$ alignment ($0.71$\,dB equal-scene; $[0.60,0.81]$). The
efficiency claim therefore rests on the backbone, while the support analysis
below concerns the final term. Fig.~\ref{fig:quiver_qualitative} shows the reference's blotching and smearing.

\begin{figure}[t]
\centering
\includegraphics[width=\columnwidth]{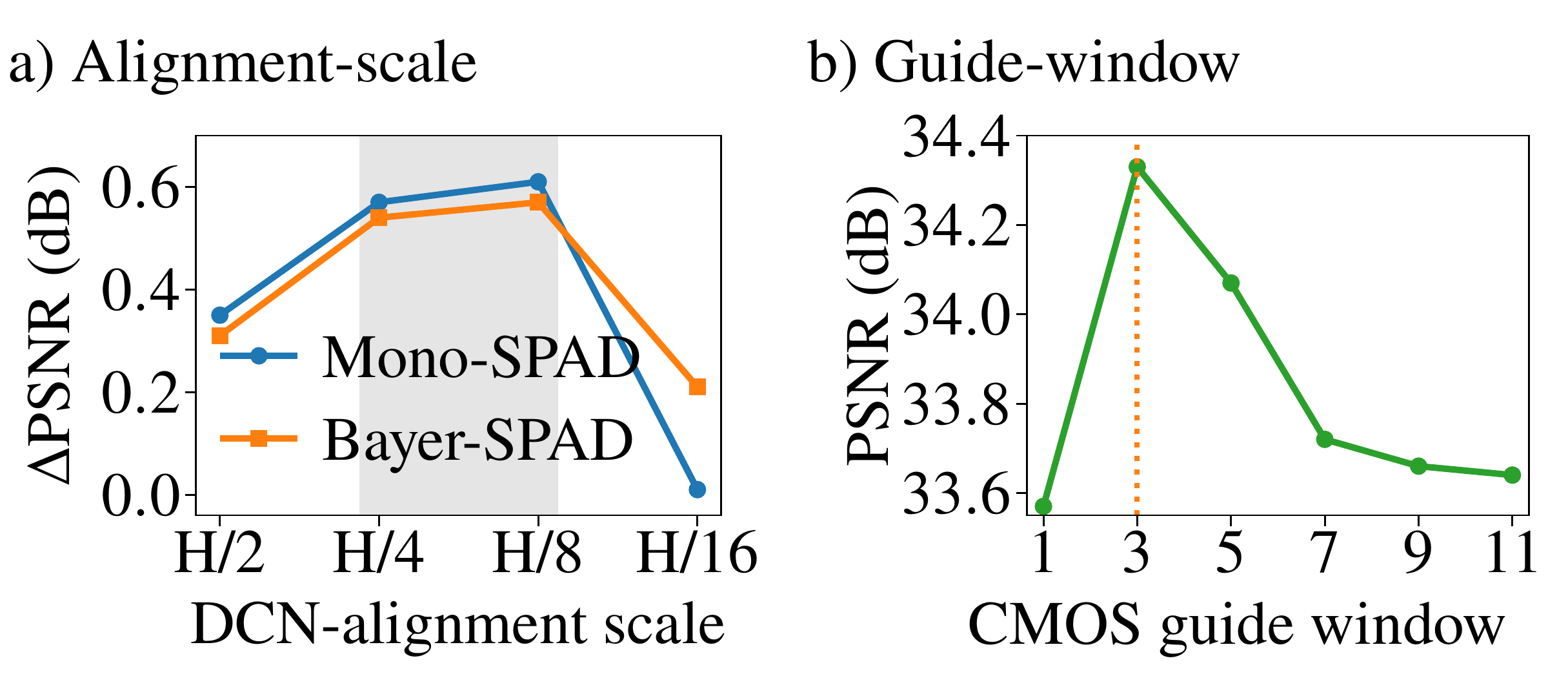}
\caption{Measurement-grounded design curves.
(a) Gain over each no-alignment baseline; the $H/4$--$H/8$ bracket
recurs under broadband sensing and independently trained RGGB-SPAD sensing.
(b) With SPAD reconstruction fixed, CMOS integration trades color
noise against motion smear and favors an interior $T_c=3$--$5$ region.}
\label{fig:design_curves}
\end{figure}

$H/4$ and $H/8$ form a narrow $37.10$--$37.14$\,dB plateau. Under equal-scene weighting, $H/8$ exceeds
$H/2$ by $0.33$\,dB $[0.24,0.43]$ and $H/16$ by $0.52$\,dB $[0.41,0.62]$.
Within the bracket the window-pooled $H/8-H/4$ gap is $0.04$\,dB and the
equal-scene gap $0.07$\,dB $[0.02,0.13]$, an order of magnitude below the
bracket-versus-extremes gaps, and the second seed reverses the in-domain
ordering; $H/4$ and $H/8$ therefore form one empirical region. Performance
falls at $H/2$, where weak evidence receives less spatial support, and at
$H/16$, where coarse features lose boundary detail and can mix distinct
motions. An independently trained RGGB-SPAD pathway at approximately one
transmitted PPP reproduces the same bracket
(Fig.~\ref{fig:design_curves}a).

\paragraph{Support under a reduced photon budget.}
We retrain all four alignment variants at $1$ PPP/frame.
On I2-2000FPS, $H/2$, $H/4$, $H/8$, and $H/16$
achieve $35.14$, $35.39$, $35.35$, and $34.96$\,dB,
respectively. On zero-shot X4K1000FPS, $H/8$ slightly
outperforms $H/4$ ($34.88$ vs.\ $34.84$\,dB).
The $H/4$--$H/8$ preference thus persists under reduced
flux, with smaller in-domain penalties at finer and coarser placements
than at nominal exposure. This stability is consistent with
the weak photon dependence suggested by the heuristic
variance--coherence model (\appref{sec:supp_pooling}; full values in \appref{sec:supp_ppp1}).

\subsection{Where Alignment Is Allocated and When It Helps}
\label{sec:evidence}

\paragraph{Spatial ordering.}
We analyze offset allocation across all ten temporal neighbors in
each 11-frame burst, aligned to center frame 6. Clean-input RAFT
provides the reference normal displacement $d_n$ for offline
computation of $\Dal$. For each scene, neighbor pair, and alignment
scale, we mean-pool the unclipped $\Dal$ map to the alignment grid
and partition it into within-pair deciles. Offset energy is the mean
squared norm of the 72 DCNv2 sampling-offset vectors per location
(eight groups and nine kernel points), normalized by its within-pair
spatial mean (\appref{sec:supp_offset_energy}). Pair statistics are averaged
within each scene before cross-scene analysis over 31 scenes.

At $H/8$, the mean scene-level Spearman correlation between offset
energy and $\Dal$ is $\rho=0.4802$ $[0.4291,0.5304]$, compared with
$0.4071$ for gradient energy, $0.4351$ for $c^2$, $0.215$ for
$d_n^2$, and $0.4663$ for $(cd_n)^2$. Spatially permuting $\Dal$
reduces the correlation to $0.0002$. Paired scene-bootstrap
differences favor $\Dal$ over gradient energy ($+0.0730$
$[+0.0313,+0.1219]$) and $c^2$ ($+0.0451$
$[+0.0031,+0.0928]$). The smaller increment over $(cd_n)^2$
($+0.0139$ $[-0.0049,0.0352]$) is not statistically conclusive,
indicating that contrast and displacement geometry account for
most of the spatial ordering. Replacing clean-input RAFT with
GMFlow~\cite{xu2022gmflow} yields a similar correlation ($0.4830$), supporting
robustness to the choice of offline reference estimator.
Additional controls are reported in \appref{sec:supp_offset_control}.

\paragraph{Allocation across support.}

\begin{figure}[t]
\centering
\includegraphics[width=\columnwidth]{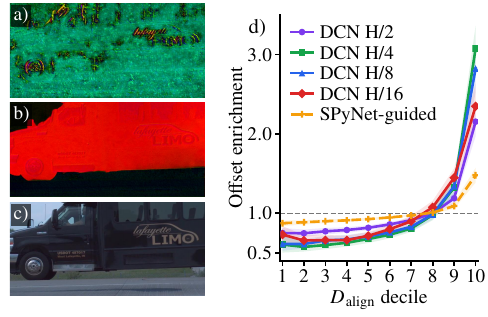}
\caption{Reference-conditioned flow and offset analysis.
(a) Flow estimated from quanta frames; (b) clean-input RAFT flow used
only to construct $d_n$; (c) displayed discrepancy between these flows;
(d) normalized mean-squared DCN offset energy by within-pair $\Dal$
decile. Intermediate placements show the strongest high-decile enrichment.
Shaded bands denote 95\% scene-bootstrap intervals.}
\label{fig:offset_energy}
\end{figure}

High-$\Dal$ regions receive enriched sampling. The highest within-pair decile
receives $2.153\times$ $[1.969,2.336]$, $3.073\times$ $[2.784,3.362]$,
$2.822\times$ $[2.518,3.127]$, and $2.347\times$ $[2.080,2.637]$ mean offset
energy at $H/2$, $H/4$, $H/8$, and $H/16$, respectively. The concentration
peaks in the same $H/4$--$H/8$ region identified by reconstruction quality
(Fig.~\ref{fig:offset_energy}d) and weakens at both resolution extremes, under an analysis that never observes
reconstruction PSNR. The finite-$B$ factor leaves the global ranking nearly unchanged but raises highest-decile enrichment from $2.70\times$ to $2.82\times$ (paired $+0.12\times$ $[+0.06,+0.20]$), sharpening allocation where detectability is highest. Scene-level observable-motion
prevalence also predicts alignment value: the fraction of pixels above a
global high-evidence threshold correlates with the $H/8$-over-no-alignment
gain ($\rho=0.446$, $p=0.012$, $[0.11,0.71]$). Both the threshold and the
clean flow are unavailable at inference. Full decile values, empty-bin handling, and further factor controls appear in \appref{sec:supp_deciles}--\appnum{sec:supp_scene_gain}.

\paragraph{Dense flow as an intermediate representation.}
Flow estimated from quanta measurements departs from the clean-input RAFT
reference near fine structure and motion boundaries
(Fig.~\ref{fig:offset_energy}a--c).
At matched $H/2$ resolution, the SPyNet-guided DCN is less
detectability-selective than direct deformable alignment: its highest
within-pair $\Dal$ decile receives $1.478\times$ mean offset-energy
enrichment, compared with $2.153\times$ for direct deformable alignment
(Fig.~\ref{fig:offset_energy}d). Flow guidance therefore produces a flatter
allocation across displacement-evidence levels, consistent both with the
reduced offset diversity of flow-conditioned deformable
alignment~\cite{chan2021understanding} and with the degradation of flow
estimation under low illumination~\cite{zheng2020dark}.

At matched $H/2$ resolution, SPyNet-guided DCN improves
over direct alignment by $0.26$\,dB on I2-2000FPS and
$0.30$\,dB on zero-shot X4K1000FPS. RAFT-small variants,
with and without pre-denoising, do not reach the best
direct $H/8$ results (\appref{sec:supp_seed}). Compared
with direct $H/8$, SPyNet achieves the same $37.14$\,dB
in-domain and slightly lower zero-shot PSNR
($36.84$ vs.\ $36.89$\,dB), while requiring $34.4$
rather than $22.4$ GFLOPs. 
Our matched-scale SPyNet improvement, which RAFT-small does not consistently reproduce, complements QUIVER's reported benefit from SPyNet-based flow
guidance~\cite[Table~4]{chennuri2024quiver}. Flow guidance may therefore aid deformable alignment through effects beyond motion-estimation accuracy. Clean-input RAFT reaches $38.72$\,dB as an oracle-input reference, not a deployable result.

\subsection{Information-Preserving Sensor Allocation}
\label{sec:dual}

We separate two questions. First, at matched nominal SPAD exposure, broadband
SPAD reaches $37.14$\,dB achromatic PSNR versus $35.38$\,dB for RGGB-SPAD, a
$1.76$\,dB pathway difference that includes filtering, Bayer sampling,
demosaicking, and reconstruction.

\begin{figure}[t]
\centering
\includegraphics[width=\columnwidth]{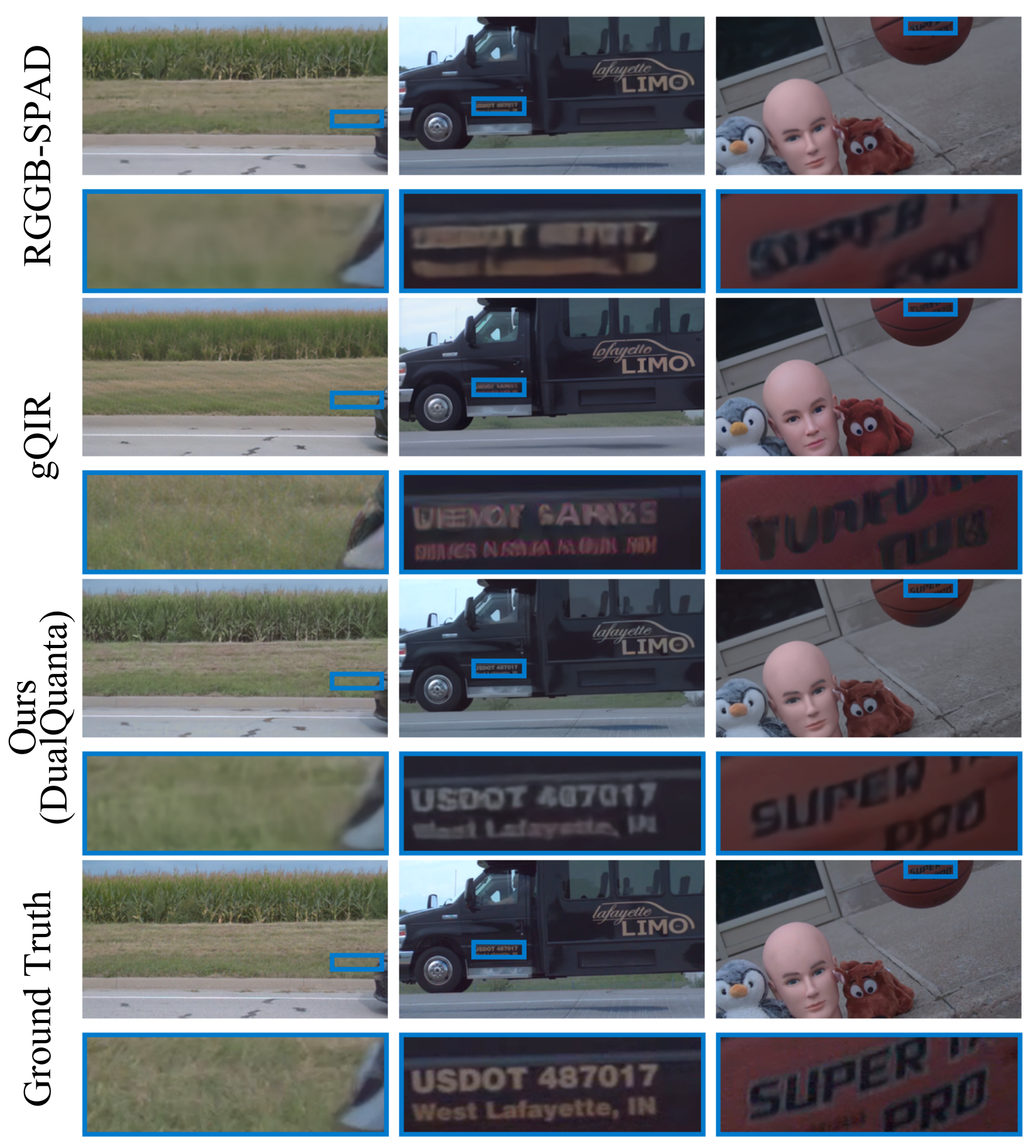}
\caption{\ours{} reconstruction.
Identical RGB crops from RGGB-SPAD, affine-aligned gQIR, and \ours{}. On text,
thin edges, and repeated geometry, gQIR renders sharp but incorrect structure,
while \ours{} retains the character geometry measured by the broadband SPAD
pathway. Additional qualitative results are in \appref{sec:supp_qualitative}.}
\label{fig:dualquanta_qualitative}
\end{figure}

Second, \ours{} keeps fine achromatic structure in the broadband SPAD and recovers color from a separately exposed, full-flux CMOS guide, so this comparison adds a sensor and does not fix total photon budget. \ours{} improves PSNR by a modest $0.61$\,dB, SSIM from $0.868$ to $0.911$, and LPIPS from $0.244$ to $0.190$, and preserves finer structure (Fig.~\ref{fig:dualquanta_qualitative}).

\begin{table}[t]
\centering
\begin{tabular*}{\columnwidth}{@{\extracolsep{\fill}}l r r r@{}}
\toprule
System & PSNR$\up$ & SSIM$\up$ & LPIPS$\down$ \\
\midrule
\multicolumn{4}{@{}l}{\emph{Within-protocol sensor systems}}\\
RGGB-SPAD & 33.72 & 0.868 & 0.244 \\
 \ours{} ($T_c{=}3$) & \textbf{34.33} & \textbf{0.911} & \textbf{0.190} \\
\midrule
\multicolumn{4}{@{}l}{\emph{Separate checkpoint diagnostic}}\\
gQIR$^{\dagger}$ & 31.15 & 0.829 & 0.208 \\
\bottomrule
\end{tabular*}

\parbox{\columnwidth}{\small
$^{\dagger}$ Released gQIR checkpoint evaluated with its published training,
$3.5$-PPP exposure convention, perceptual objective, and scene-wise affine
radiometric alignment; calibration and raw scores appear in \appref{sec:supp_gqir_transfer}.
}

\caption{Simulated sensing systems and a separate generative-prior diagnostic.
The RGGB-SPAD and \ours{} rows use matched evaluation but \ours{} adds a
full-flux CMOS guide. At
$256\times256$, the RGGB-SPAD restorer uses 5.15M parameters and
22.4 GFLOPs whereas \ours{} uses 9.43M parameters and 26.04 GFLOPs.}
\label{tab:sensing}
\end{table}

\paragraph{Measurement evidence and generative reconstruction.}
The gQIR diagnostic improves LPIPS over RGGB-SPAD but lowers PSNR and SSIM (Table~\ref{tab:sensing}), consistent with sharp reconstruction under measurements that weakly constrain scene geometry. In Fig.~\ref{fig:dualquanta_qualitative}, affine-aligned gQIR renders crisp glyphs with altered character geometry, while \ours{} retains the geometry measured by the broadband SPAD.

\paragraph{Exposure window calibration.} Short guide integrations are noise-limited, while long ones smear motion and mix chromaticity. $T_c=3$ is best ($34.33$\,dB), outperforming $T_c=1$ and $T_c=11$ by $0.76$ and $0.86$\,dB under equal-scene weighting (Fig.~\ref{fig:design_curves}b).

\section{Discussion, Scope, and Limitations}
\label{sec:scope}
The local bound assumes brightness constancy, small motion, known local
structure, and unbiased estimation. A single gradient constrains only
normal displacement, and occlusions, appearance changes, and weak texture
limit applicability. Alignment support is varied through pyramid level, which also changes receptive field and features; the two-flux sweep supports the intermediate trade-off but cannot resolve the $\kappa^{-1/4}$ exponent. The $H/4$--$H/8$ range is tied to the tested NAFNet U-Net and $256\times256$ training crops; patch- and attention-based backbones were not studied. The full derivation appears in \appref{sec:supp_deriv}.

At the nominal operating point, the exact finite-$B$ and Poisson factors rank most pixels similarly; finite $B$ mainly improves absolute-precision and saturation predictions, while still raising highest-decile offset enrichment. $\Dal$ requires clean-scene intensity and a clean-input flow reference; clean-input RAFT is an informative-observation reference, not an attainable target, and how much of its gain noisy measurements can recover remains open. Real-data validation must also address sensor nonidealities, calibration, and synchronization.

The color study simulates synchronized, calibrated, co-registered sensors,
with independently collected full flux in both apertures. Its RGB comparison
therefore does not control total photon budget or sensor count; beam-split, guide-matched, and misregistration experiments remain open. Because structure comes from $\hat S$, misregistration should mainly misplace color near boundaries. Although \ours{}
improves average metrics, it can underperform RGGB-SPAD on individual scenes.
The observed failures include highly saturated objects with broad, smooth
surfaces, subtle intra-hue variations, and fine color boundaries. In such
cases, the lower-rate CMOS guide may not preserve all local chromatic detail,
and temporal integration can mix colors across motion or object boundaries,
leading to inaccurate shading.
Representative examples appear in \appref{sec:supp_qualitative}.

\section{Conclusion}
\label{sec:conclusion}

A validated finite-$B$ normal-displacement bound and reconstruction-trained offset analysis connect photon-limited detectability to alignment behavior. Reduced-flux, cross-dataset, and cross-sensor experiments favor an empirical $H/4$--$H/8$ placement range for the tested architecture, where one deformable stage captures most multiscale gain at lower cost; SPyNet helps at matched resolution but not over the best direct configuration. Broadband SPAD retains more achromatic detail than RGGB-SPAD at matched exposure, and the simulated \ours{} system adds a CMOS color guide with an intermediate integration optimum. Future work includes observation-derived confidence, real-sensor validation, and architecture-independent alignment support.

\section*{Acknowledgments}
This work was conducted during the first author's internship
at Pentas Vision Pte. Ltd., Singapore.

\paragraph{Use of AI Tools.}
Generative AI tools (ChatGPT, Codex, and Claude Code) were used to polish author-written text and assist with software development. The authors verified all AI-assisted work and take full responsibility for the manuscript, experiments, and results.

\bibliography{aaai2027}

\clearpage
\appendix
\setcounter{secnumdepth}{2}
\numberwithin{equation}{section}
\setcounter{figure}{0}\renewcommand{\thefigure}{S\arabic{figure}}
\setcounter{table}{0}\renewcommand{\thetable}{S\arabic{table}}
\twocolumn[{\centering{\Large\bfseries Technical Appendix\par}\vskip 1.5em}]
This appendix contains material deferred from the main paper. Section~A gives the full finite-$B$ derivation, limiting regimes,
unit-SNR indicators, color-filter corollary, support model, and assumptions.
Section~B reports the nuisance-aware shift--gain validation, fixed-flux
sub-exposure sweep, likelihood-misspecification control, identifiability stress
test, and aperture geometry. Section~C reconciles PPP conventions, summarizes
the Stage~1 and \ours{} architectures, explains
exposure inversion and the photon-domain target, documents the matched QUIVER
retraining, and specifies the cascaded alignment variant, CMOS guide, and color
loss. Section~D gives the
scene-bootstrap and metric aggregation procedures. Section~E collects the
published-protocol context, gQIR raw and affine-calibrated scores, RGGB-SPAD
and CMOS guide sweeps, direct-RGB control, second-seed and RAFT-small results,
complete tested depth-by-flux values, and additional QUIVER and heterogeneous-sensing qualitative comparisons.
Section~F provides the complete offset controls, decile and empty-bin handling,
support-wise enrichment, a qualitative scale-by-scale comparison of flow,
detectability, and learned alignment responses, the finite-$B$ tail control,
and scene-level analysis of when alignment helps.

\section{Finite-$B$ Photon Information for Local
Displacement}
\label{sec:supp_deriv}

This section derives the local information expression used in the
``Local Normal-Displacement Information'' subsection of the main paper: it specializes the photon-statistical Fisher information of
a finite number of binary sub-exposures to the local displacement parameter
of a few-bit quanta video measurement. The derivation combines (i) the
binary/oversampled Poisson sensing model used in QIS
analysis~\cite{yang2012bits,fossum2013modeling,elgendy2018threshold} with
(ii) the brightness-constancy/aperture-problem chain rule underlying
classical registration and optical
flow~\cite{horn1981determining,lucas1981iterative,yetik2006performance,aguerrebere2016fundamental};
Sec.~\ref{sec:supp_novelty} states precisely which elements are inherited
and which are new.

\subsection{Accumulated-Bernoulli Measurement}
Let $\lambda(x)>0$ denote the expected number of incident photons at pixel
$x$ over one video-frame measurement interval. This interval is divided into
$B$ independent binary sub-exposures, each with mean photon count
$\lambda(x)/B$. Each binary sub-exposure fires if at least one photon is
detected:
\begin{equation}
\begin{split}
b_j(x)&\sim\mathrm{Bernoulli}\!\left(p(\lambda(x))\right),\\
p(\lambda)&=1-e^{-\lambda/B},\quad j=1,\ldots,B.
\end{split}
\end{equation}
The observed few-bit count and its normalization are
\begin{equation}
\begin{split}
C(x)&=\sum_{j=1}^{B}b_j(x)\sim\mathrm{Binomial}\!\left(B,p(\lambda(x))\right),\\
Y(x)&=C(x)/B.
\end{split}
\end{equation}
Thus $B$ is the number of binary sub-exposures. The count $C$ takes $B{+}1$
possible values, so the effective stored bit depth is
$\lceil\log_2(B{+}1)\rceil$, not $B$ bits. When a prior work reports the
exposure per binary frame as $\mu$, the corresponding total exposure in this
notation is $\lambda=B\mu$; for the seven-averaged nano-burst of gQIR,
$B{=}7$, and QUIVER's per-video-frame PPP is exactly $\lambda$.

\subsection{Fisher Information for Photon Intensity}
For a binomial observation $C\sim\mathrm{Binomial}(B,p(\lambda))$, the
Fisher information for $\lambda$ is
\begin{equation}
I_\lambda(\lambda)=B\frac{\left(\partial p/\partial\lambda\right)^2}{p(1-p)}.
\end{equation}
Since $p(\lambda)=1-e^{-\lambda/B}$ and
$\partial p/\partial\lambda=\tfrac{1}{B}e^{-\lambda/B}$,
\begin{equation}
I_\lambda(\lambda)
=B\frac{B^{-2}e^{-2\lambda/B}}{(1-e^{-\lambda/B})e^{-\lambda/B}}
=\frac{1}{B(e^{\lambda/B}-1)}.
\end{equation}
As $B\to\infty$, $e^{\lambda/B}-1=\lambda/B+O(B^{-2})$, so
$I_\lambda(\lambda)\to1/\lambda$, recovering the unquantized Poisson Fisher
information. The exposure-referred intensity SNR squared is
\begin{equation}
\lambda^2 I_\lambda(\lambda)=\frac{\lambda^2}{B(e^{\lambda/B}-1)},
\end{equation}
the finite-$B$ version of the QIS exposure-referred SNR
factor~\cite{fossum2013modeling}.

\subsection{From Intensity Information to Displacement Information}
Consider a local translation $\mathbf{d}=(d_x,d_y)^\top$. Under brightness
constancy the photon field observed at pixel $x$ is
$\lambda_{\mathbf d}(x)=\lambda_0(x-\mathbf d)$, so for small displacement
$\partial\lambda_{\mathbf d}(x)/\partial\mathbf d=-\nabla\lambda_0(x-\mathbf d)$.
The sign does not affect Fisher information. By the chain rule, the per-pixel
Fisher information matrix for the 2D displacement vector is
\begin{equation}
\mathbf{J}_{\mathbf d}(x)=I_\lambda(\lambda(x))\,
\nabla\lambda(x)\,\nabla\lambda(x)^\top.
\label{eq:rank1}
\end{equation}
This matrix is rank-one for a single pixel: it constrains only the
displacement component along the image gradient, leaving the orthogonal
component undetermined. Equation~\ref{eq:rank1} is the photon-limited
counterpart of the classical aperture problem---a single local measurement
supplies one constraint for two flow components, exactly as in
Horn--Schunck~\cite{horn1981determining} and
Lucas--Kanade~\cite{lucas1981iterative}.

Let $\mathbf{n}(x)=\nabla\lambda(x)/\|\nabla\lambda(x)\|$ be the local normal
direction and write the scalar normal displacement as
$d_n=\mathbf{n}^\top\mathbf{d}$. Then
\begin{equation}
I_{d_n}(x)=\|\nabla\lambda(x)\|^2 I_\lambda(\lambda(x)).
\end{equation}
Defining the relative contrast $c(x)=\|\nabla\lambda(x)\|/\lambda(x)$,
\begin{equation}
I_{d_n}(x)=c(x)^2\frac{\lambda(x)^2}{B(e^{\lambda(x)/B}-1)}
=c(x)^2\,\kappa(\lambda(x),B),
\end{equation}
with $\kappa(\lambda,B)=\lambda^2/[B(e^{\lambda/B}-1)]$. For any unbiased
local estimator $\hat d_n$, the Cram\'er--Rao
inequality~\cite{kay1993estimation} gives
$\mathrm{Var}(\hat d_n)\ge 1/[c^2\kappa(\lambda,B)]$, equivalently
\begin{equation}
\frac{d_n^2}{\mathrm{Var}(\hat d_n)}\le \Dal =(c\,d_n)^2\,\kappa(\lambda,B),
\end{equation}
which is the boxed result in the ``Local Normal-Displacement Information''
subsection of the main paper. The squared displacement SNR separates
into a scene term $(c\,d_n)^2$ and a photon-statistics term
$\kappa(\lambda,B)$. We call $\Dal$ the \emph{alignment detectability}; the
subscript distinguishes it from unrelated uses of $D$ in the sensing
literature.

If the reference frame is also photon-limited with the same statistics, a
small-shift difference approximation doubles the measurement noise and
halves the available local information; the right-hand side is then
approximately $(c\,d_n)^2\kappa(\lambda,B)/2$. This factor is a working
approximation: formal pairwise and multi-image registration bounds depend on
whether the underlying image is known, unknown deterministic, or
stochastic~\cite{robinson2004fundamental,yetik2006performance,aguerrebere2016fundamental},
and we invoke it only to set the order of magnitude of the unit-SNR contrast
threshold below.

\subsection{Behavior of the Photon-Information Factor}
\label{sec:supp_kappa}
\begin{figure}[t]
\centering
\includegraphics[width=\columnwidth]{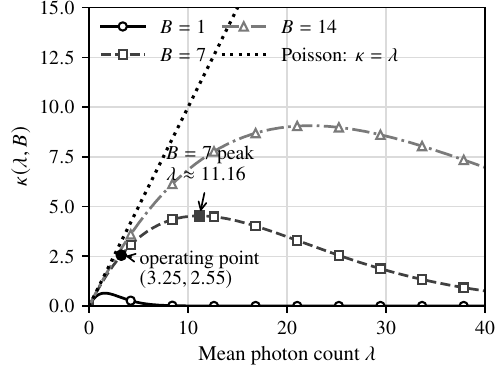}
\caption{Behavior of the photon-information factor $\kappa(\lambda,B)$.
The finite-$B$ factor approaches the Poisson limit $\kappa=\lambda$ at low
occupancy, peaks at $\lambda\approx1.59B$, and then decreases under binary
saturation. Markers indicate the nominal operating point $(\lambda,B)=(3.25,7)$,
for which $\kappa\approx2.55$, and the finite-$B$ maxima.}
\label{fig:supp_kappa}
\end{figure}

Let $x=\lambda/B$, so $\kappa(\lambda,B)=B\,x^2/(e^x-1)$. Differentiating and
setting the result to zero gives $2x(e^x-1)-x^2e^x=0$, equivalently
\begin{equation}
(2-x)e^x=2,
\end{equation}
whose nonzero solution is $x^\star\approx1.5936$, i.e.\
$\lambda^\star\approx1.59\,B$. Hence $\kappa$ is non-monotone in flux: it
grows in the low-flux regime, peaks at $\lambda\approx1.59B$, then decreases
under binary saturation. For $\lambda\ll B$,
\begin{equation}
\kappa(\lambda,B)=\lambda\left[1-\frac{\lambda}{2B}+O\!\left((\lambda/B)^2\right)\right]
\approx\lambda\quad(\text{Poisson}),
\end{equation}
and for $\lambda\gg B$, $\kappa(\lambda,B)\sim(\lambda^2/B)e^{-\lambda/B}\to0$.
At the operating point of the main experiments, $(\lambda,B)=(3.25,7)$,
\begin{equation}
\kappa(3.25,7)=\frac{3.25^2}{7(e^{3.25/7}-1)}\approx2.55.
\end{equation}
A known-reference unit-SNR condition is $c\,|d_n|\gtrsim1/\sqrt{2.55}\approx0.63$;
with two equally noisy frames the heuristic becomes
$c\,|d_n|\gtrsim\sqrt{2/2.55}\approx0.89$. This is why local flow evidence
concentrates at edges and texture: away from high-contrast structure $c$ is
small and the local CRB is large. Figure~\ref{fig:supp_kappa} visualizes the
non-monotone behavior of $\kappa$ across flux and sub-exposure count. \mfig{fig:overview} and Sec.~\ref{sec:supp_offset_control} provide the empirical spatial
counterpart of this statement.

\subsection{Color-Filter Attenuation Corollary}
For a color-filtered measurement with scalar transmission $\rho\in(0,1]$,
suppose the only effect is photon attenuation: $\lambda_\rho=\rho\lambda$,
$\nabla\lambda_\rho=\rho\nabla\lambda$. The relative contrast is unchanged,
$\|\nabla\lambda_\rho\|/\lambda_\rho=\|\nabla\lambda\|/\lambda$, so
\begin{equation}
\frac{\Dal^{\mathrm{color}}}{\Dal^{\mathrm{mono}}}
=\frac{\kappa(\rho\lambda,B)}{\kappa(\lambda,B)}
=\rho^2\frac{e^{\lambda/B}-1}{e^{\rho\lambda/B}-1}
\xrightarrow{\lambda\ll B}\rho.
\end{equation}
Thus, before considering Bayer subsampling and demosaicking, color filtering
reduces local achromatic displacement information roughly in proportion to
the transmitted photon fraction. This scalar result predicts the
\emph{direction} of the monochrome-versus-Bayer ordering; the end-to-end
Bayer experiment additionally includes spatial subsampling,
demosaicking~\cite{gharbi2016demosaic}, and learned reconstruction effects,
so the measured $+1.76$\,dB is not expected to match $\rho$ quantitatively.

\subsection{Pooling and Support Trade-Off}
\label{sec:supp_pooling}
For a window $W$ of pixels sharing the same local displacement $\mathbf{d}$,
independent measurements add Fisher information:
$\mathbf{J}_W=\sum_{x\in W}I_\lambda(\lambda(x))\nabla\lambda(x)\nabla\lambda(x)^\top$.
For a scalar normal displacement with approximately constant photon factor
$\kappa$ and mean squared relative contrast $\langle c^2\rangle$, this
reduces to $\mathrm{Var}(\hat d_n)\gtrsim1/[|W|\langle c^2\rangle\kappa]$;
for an $\ell\times\ell$ window, $|W|=\ell^2$ and
\begin{equation}
\mathrm{Var}(\hat d_n)\gtrsim\frac{1}{\ell^2\langle c^2\rangle\kappa}.
\end{equation}
This variance term favors larger windows. Larger windows also become more
likely to cross motion boundaries or mix pixels with different displacements.
Modeling this with a coherence term $\eta(\ell/L)^2$, where $L$ is a
characteristic motion-coherence length and $\eta$ is scene dependent, gives
\begin{equation}
\widetilde{\mathcal R}(\ell)\gtrsim
\frac{1}{\kappa\langle c^2\rangle\ell^2}+\eta\left(\frac{\ell}{L}\right)^2.
\end{equation}
Differentiating,
$-2/(\kappa\langle c^2\rangle\ell^3)+2\eta\ell/L^2=0$, so
\begin{equation}
\ell^\star=\left(\frac{L^2}{\eta\kappa\langle c^2\rangle}\right)^{1/4}.
\end{equation}
The existence of this intermediate support is a general consequence of
variance reduction and motion coherence; it is not specific to finite-$B$
sensing. Accumulated-Bernoulli statistics enter through the information factor
$\kappa$ in the variance term. The model is local and predictive, not a global
registration theorem. Its fourth-root dependence moderates the response of
support to photon information, while the unknown scene quantities $L$ and
$\eta$ prevent an exact prediction of network depth. The main experiments
therefore evaluate a broad support bracket and its recurrence across the
monochrome and RGGB-SPAD pathways (\mtab{tab:stage1} and \mfig{fig:design_curves}a; full
RGGB-SPAD values in Table~\ref{tab:supp_bayer}).

\subsection{Novelty Boundary}
\label{sec:supp_novelty}
The Binomial QIS intensity Fisher information and its exposure-referred SNR
factor are inherited~\cite{yang2012bits,fossum2013modeling}. The gradient
geometry, local aperture problem, and classical registration bounds are also
inherited~\cite{horn1981determining,lucas1981iterative,
robinson2004fundamental,yetik2006performance,aguerrebere2016fundamental}.
The analytical contribution is to propagate the accumulated-Bernoulli
intensity term through the brightness-constancy displacement parameter,
yielding rank-one local displacement information and $\Dal$ with explicit
sub-exposure dependence. The empirical contribution connects the resulting
spatial ordering to reconstruction-trained deformable offsets and studies
alignment support and motion representation under a matched restoration
protocol. The variance--coherence model formalizes a general support trade-off;
finite-$B$ sensing specifies its measurement-information term. The
color-filter ratio is a sensing corollary of the same photon factor.

\section{Controlled Displacement Validation}
\label{sec:supp_validation}

\subsection{Identifiable Joint Shift--Gain Experiment}
The principal validation uses a translated asymmetric Gaussian-mixture profile
whose shape cannot be absorbed into a global exposure change:
\begin{equation}
\begin{aligned}
\lambda_i(d,a)&=a\,f(x_i-d),\\
x_i&=i-7.5,\qquad i=0,\ldots,15,\\
f(x)&=0.02+0.7e^{-(x+0.35)^2/2}\\
&\quad+0.4e^{-(x-0.45)^2/(2\cdot1.3^2)}.
\end{aligned}
\label{eq:supp_identifiable_profile}
\end{equation}
Numerically, $f(x_i)/f(x_i-d)$ varies across pixels for every tested nonzero
shift, confirming that translation is not a constant multiplicative rescaling.
The gain $a$ is chosen per condition so that
$\frac1{16}\sum_i\lambda_i(d^\star,a)=\bar\lambda$, but it is hidden from the
estimator. The unknown parameter is $\theta=(d,\log a)^\top$.

We fix $B=7$ and test
$\bar\lambda\in\{1,3.25,7,11,14\}$. For each flux, we use
$d^\star\in\{0.10,0.25,0.40\}$ and $10{,}000$ independent trials per
condition. Counts are sampled independently as
\begin{equation}
C_i\sim\mathrm{Binomial}\!\left(
B,1-e^{-\lambda_i(d^\star,a^\star)/B}\right).
\end{equation}
All conditions and trials use the same fixed domains
$d\in[-1,1]$ and $a\in[10^{-3},10^3]$. The estimator performs a
$151\times121$ coarse grid search in $(d,\log a)$ and a
$21\times21$ local refinement spanning two coarse steps around that trial's
coarse likelihood maximizer. Neither domain nor refinement is centered on the
ground truth. The seed is \texttt{20260724}; variance intervals use $2{,}000$
bootstrap resamples over the $10{,}000$ trials.

\subsection{Nuisance-Aware Information Bounds}
\label{sec:supp_nuisance}
Let
\begin{equation}
\mathbf g_i=
\frac{\partial\lambda_i}{\partial(d,\log a)}
=
\begin{bmatrix}
-a f'(x_i-d)\\
\lambda_i
\end{bmatrix}.
\end{equation}
The accumulated-Bernoulli and Poisson information matrices are
\begin{equation}
\begin{aligned}
\mathbf J_{\mathrm{exact}}
&=\sum_i
\frac{\mathbf g_i\mathbf g_i^\top}
{B(e^{\lambda_i/B}-1)},\\
\mathbf J_{\mathrm{Pois}}
&=\sum_i
\frac{\mathbf g_i\mathbf g_i^\top}{\lambda_i}.
\end{aligned}
\label{eq:supp_joint_fisher}
\end{equation}
Because gain is jointly estimated, the relevant displacement bounds are
$V_{\mathrm{exact}}=[\mathbf J_{\mathrm{exact}}^{-1}]_{dd}$ and
$V_{\mathrm{Pois}}=[\mathbf J_{\mathrm{Pois}}^{-1}]_{dd}$. This
nuisance-aware form avoids granting the estimator oracle knowledge of exposure.

\begin{figure*}[t]
\centering
\includegraphics[width=0.98\textwidth]{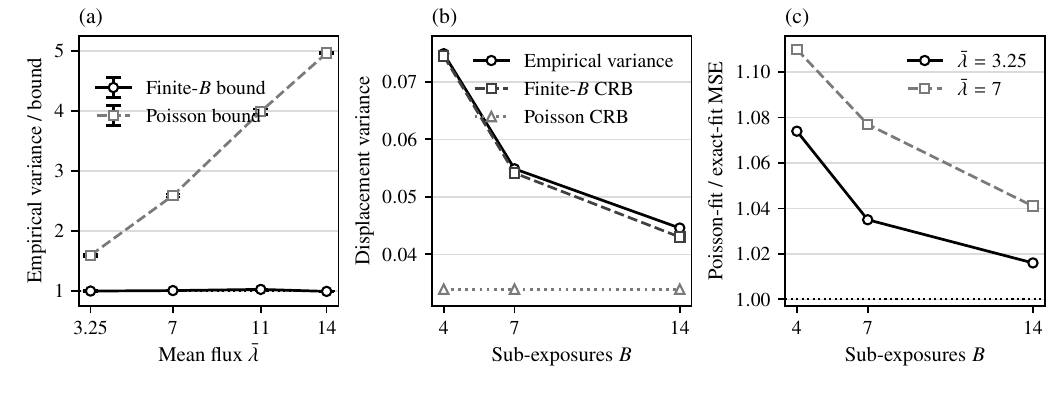}
\caption{Fixed-domain validation and likelihood misspecification.
(a) For the identifiable Gaussian-mixture profile at $B=7$,
empirical variance tracks the nuisance-adjusted finite-$B$ CRB across valid
flux levels and three true shifts; the Poisson CRB becomes increasingly
optimistic. (b) At fixed $3.25$ PPP, empirical variance and the
finite-$B$ bound change with the number of binary sub-exposures, while the
Poisson prediction is $B$-invariant. (c) Fitting the same counts
with a misspecified Poisson likelihood incurs higher displacement MSE, with
the largest penalty at smaller $B$ and higher flux.}
\label{fig:supp_joint_validation}
\end{figure*}

\subsection{Calibration Results and Validity Region}
Table~\ref{tab:supp_joint_flux} aggregates the three tested shifts, and Fig.~\ref{fig:supp_joint_validation} plots the flux, sub-exposure, and misspecification results. All
$12$ conditions with $\bar\lambda\ge3.25$ satisfy the predefined
coarse-boundary criterion below $1\%$. Across them, empirical variance differs
from the exact finite-$B$ prediction by at most $3.9\%$, whereas the Poisson
prediction becomes $1.58$--$4.98\times$ too small. Squared bias contributes
at most $0.057\%$ of MSE, so variance and MSE are numerically indistinguishable
for these conditions.

\begin{table}[ht]
\centering
\small
\begin{tabular}{@{}cccc@{}}
\toprule
$\bar\lambda$ & Emp./exact & Emp./Poisson & Max boundary\\
\midrule
3.25 & [0.989, 1.011] & [1.578, 1.613] & 0.69\%\\
7.00 & [0.997, 1.019] & [2.565, 2.615] & 0.14\%\\
11.0 & [1.016, 1.039] & [3.942, 4.032] & 0.13\%\\
14.0 & [0.987, 1.002] & [4.943, 4.982] & 0.14\%\\
\bottomrule
\end{tabular}
\caption{Fixed-domain Gaussian-mixture validation. Ranges span
$d^\star\in\{0.10,0.25,0.40\}$. Refined boundary-hit fractions are at most
$0.44\%$ over all valid conditions.}
\label{tab:supp_joint_flux}
\end{table}

At $\bar\lambda=1$, coarse boundary-hit fractions are $1.34\%$, $2.98\%$,
and $5.94\%$ for the three shifts. These conditions are flagged before
summarizing agreement because the generic fixed-domain estimator encounters a
global low-flux identifiability limit. An oracle-centered search would hide this failure by restricting optimization to a neighborhood of the truth.

\subsection{Sub-Exposure Dependence}
Table~\ref{tab:supp_B_dependence} holds mean flux and displacement fixed while
varying $B$. The Poisson bound is constant because it has no sub-exposure
parameter. Empirical variance instead follows the finite-$B$ prediction,
decreasing as more binary measurements reduce saturation loss. The
empirical-to-exact ratios are $1.005$, $1.013$, and $1.037$ for
$B=4,7,14$.

\begin{table}[ht]
\centering
\small
\begin{tabular}{@{}ccccc@{}}
\toprule
$B$ & Emp. var. & Finite-$B$ & Poisson & MSE ratio\\
\midrule
4  & 0.07488 & 0.07449 & 0.03394 & 1.074\\
7  & 0.05486 & 0.05413 & 0.03394 & 1.035\\
14 & 0.04457 & 0.04300 & 0.03394 & 1.016\\
\bottomrule
\end{tabular}
\caption{Sub-exposure dependence at $\bar\lambda=3.25$ and
$d^\star=0.25$. The middle columns report the empirical variance, finite-$B$
CRB, and Poisson CRB. The last column compares estimators fitted to the same
accumulated-Bernoulli counts.}
\label{tab:supp_B_dependence}
\end{table}

The estimator comparison is repeated at $\bar\lambda=7$. The
misspecified-Poisson/exact MSE ratios are $1.110$, $1.077$, and $1.041$ for
$B=4,7,14$. Across both flux levels, the correct likelihood lowers MSE most at
smaller $B$ and higher occupancy. These ratios quantify practical model
misspecification; no architecture or network inference is involved.

\subsection{Global Identifiability Stress Test}
A single logistic transition,
$f_{\mathrm{log}}(x)=0.02+[1+\exp(-x/1.2)]^{-1}$, provides a harder
shift--gain problem. The joint Fisher matrices for $(d,\log a)$ have condition
numbers of approximately $22$--$33$, compared with $1.0$--$1.6$ for the
asymmetric Gaussian mixture. Under the same fixed domains, all logistic
conditions are boundary affected: coarse boundary-hit fractions range from
$17\%$ to $52\%$, and refined hits from $77\%$ to $88\%$. These cases
therefore fall outside the regime in which the local CRB is expected to
predict the variance of the global estimator. The flat plateaus can admit
distant shift--gain combinations with similar likelihood. This negative
control distinguishes local Fisher conditioning from global identifiability
and is not included in the calibration averages.

\subsection{Aperture Geometry}
\begin{figure}[ht]
\centering
\includegraphics[width=\columnwidth]{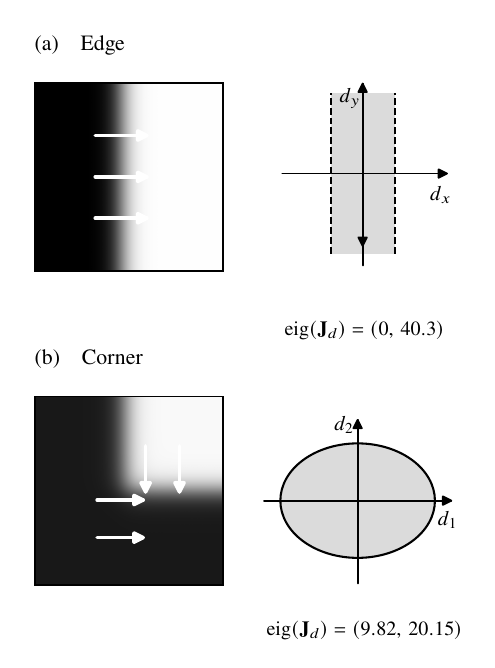}
\caption{Aperture geometry under the photon likelihood. The edge
patch gives a rank-one Fisher matrix and an unbounded tangential uncertainty
stripe; the corner patch is full rank and gives a compact ellipse.}
\label{fig:supp_aperture}
\end{figure}

For an edge patch and a corner patch, we compute the analytic matrix
$\mathbf J_{\mathbf d}=\sum_i I_\lambda(\lambda_i)
\nabla\lambda_i\nabla\lambda_i^\top$. The edge eigenvalues are $(0,40.3)$,
with the null eigenvector tangent to the edge. The corner eigenvalues are
$(9.82,20.15)$, giving ratio $0.487$ and determinant $197.9$. Thus one edge
leaves tangential motion unbounded, while two gradient orientations produce a finite two-dimensional uncertainty ellipse (Fig.~\ref{fig:supp_aperture}).

\paragraph{Implementation sanity checks.}
An exponential profile
$\lambda_i(d)=\bar\lambda\exp(c(x_i-d))$ satisfies
$\lambda_i(d)=\bar\lambda e^{-cd}e^{cx_i}$, making translation exactly
equivalent to global exposure scaling. It remains useful as an implementation
check of the intensity-to-parameter chain rule, but it is not used as evidence
for spatial displacement identifiability. Scalar pooled-count inversions are
likewise retained only as code diagnostics.

\section{Protocol Notes}
\label{sec:supp_protocol}

\begin{figure*}[t]
\centering
\includegraphics[width=0.98\textwidth]{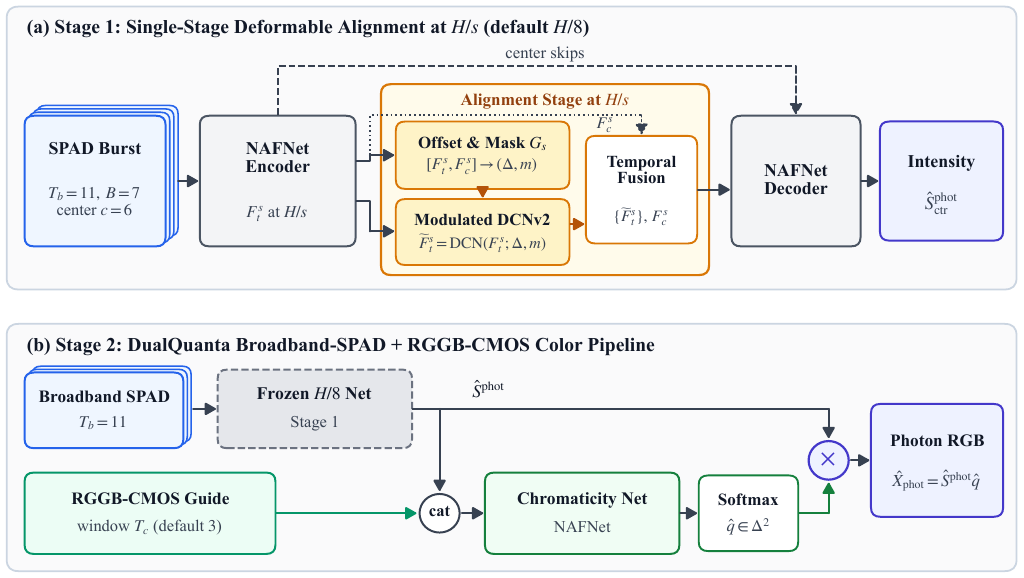}
\caption{Overview of the tested restoration and sensing pipelines.
(a) Stage~1 encodes an 11-frame broadband SPAD burst with a compact NAFNet U-Net, performs one center-referenced modulated DCNv2 alignment stage at resolution $H/s$ (default $H/8$) with no flow supervision, fuses aligned neighbors with the center feature, and decodes photon-domain intensity $\hat S_{\mathrm{ctr}}^{\mathrm{phot}}$.
(b) Stage~2 (\ours{}) freezes the $H/8$ intensity network and trains a separate NAFNet chromaticity network per integration window $T_c$ (default $T_c{=}3$) from $\hat S^{\mathrm{phot}}$ and a packed, co-registered full-flux RGGB-CMOS guide, recomposing $\hat X_{\mathrm{phot}}=\hat S^{\mathrm{phot}}\hat q$.}
\label{fig:supp_pipeline}
\end{figure*}

Figure~\ref{fig:supp_pipeline} summarizes the Stage~1 single-stage deformable alignment restorer and the Stage~2 \ours{} broadband-SPAD/RGGB-CMOS pipeline detailed below.

\subsection{Flux Conventions Across Prior Pipelines}
\label{sec:supp_flux}
Prior few-bit pipelines report exposure using two different conventions,
which the accumulated-Bernoulli measurement equation in the main paper unifies. QUIVER~\cite{chennuri2024quiver}
reports a per-video-frame photons-per-pixel (PPP) value; in our notation
this is $\lambda$, the total expected count over the $B$ sub-exposures that
form one video frame. gQIR~\cite{gqir2026} models each binary sub-exposure
directly as $\mathrm{Bern}(1-e^{-\mu})$ with a per-binary-exposure mean $\mu$.
The two are related by
\begin{equation}
\lambda=B\mu.
\end{equation}
The $B{=}1$ Bernoulli endpoint and the $B{=}7$ accumulated measurement are
therefore members of the same
$\mathrm{Binomial}(B,1-e^{-\lambda/B})$ family. gQIR also averages seven
Bernoulli realizations but reports the per-binary-exposure mean $\mu$;
QUIVER and this work report the corresponding per-video-frame exposure
$\lambda=B\mu$. All flux values quoted in the main paper (e.g.\ $3.25$
PPP/frame) are $\lambda$ unless a per-binary-exposure mean is stated. This
mapping places the reported operating points on the common
$\kappa(\lambda,B)$ factor analyzed in the main paper.
\subsection{Exposure and Identifiability}
\label{sec:supp_exposure_identifiability}

For each burst $\mathcal B_t$, we choose a burst-shared scale
\[
\alpha_t=
\frac{\bar\lambda_{\mathrm{frame}}}
{T_b^{-1}\sum_{\tau\in\mathcal B_t}
 \mathbb E_{\mathbf x}[S_\tau(\mathbf x)]},
\qquad
\lambda_\tau(\mathbf x)=\alpha_t S_\tau(\mathbf x),
\]
with $\bar\lambda_{\mathrm{frame}}=3.25$ PPP/frame in the principal
experiments. This preserves relative brightness within a burst while setting
the mean simulated photon flux to the chosen operating point. The
accumulated-Bernoulli measurement is then
\[
C_\tau(\mathbf x)\sim
\operatorname{Binomial}\!\left(
B,\,
1-\exp[-\lambda_\tau(\mathbf x)/B]
\right).
\]

Because $\alpha_t$ is computed from the clean burst mean, it is a
simulation-side normalization rather than a quantity inferred by the
restoration network. A physical deployment would require an equivalent
radiometric calibration or a measurement-based estimate of the exposure
scale; that estimation step is not evaluated here.

The burst normalization removes the native mean brightness from the photon
input. Pairing this input with a target left at native scene scale would
therefore require the burst-dependent inverse scale to be supplied separately.
We instead supervise the monochrome and RGB pathways with exposure-matched
photon-domain targets,
\[
S_{\mathrm{ctr}}^{\mathrm{phot}}=\alpha_t S_{\mathrm{ctr}},
\qquad
X_{\mathrm{phot}}=\alpha_t x_{\mathrm{ctr}}^{\lin}.
\]
The measurement and target consequently share the same burst-dependent photon
scale. At evaluation, predictions are returned to scene scale using the same
simulation gain $\alpha_t$, as specified in
Sec.~\ref{sec:supp_stats_notes}.

The retrained QUIVER baseline and the other evaluated methods use the same
burst normalization, forward model, photon-domain target, data split, and
evaluator. \mtab{tab:stage1} is therefore a within-protocol comparison under
the same simulated exposure convention.

\subsection{Protocol-Matched QUIVER Retraining}
\label{sec:supp_quiver_retrain}

For the protocol-matched baseline, we retain the original QUIVER
architecture~\cite{chennuri2024quiver}, with 64 feature channels, 12
reconstruction blocks, and 156.75M parameters. We replace its original
measurement simulator and target construction with the same $T_b{=}11$,
$B{=}7$, per-burst-normalized $3.25$-PPP forward model and photon-domain
target used by the other methods in \mtab{tab:stage1}.

Because of its substantially larger architecture, QUIVER uses a separate
optimization schedule from our compact models. It is trained for 200 epochs
with $2{,}000$ parameter updates per epoch, giving $400{,}000$ updates in
total, using batch size 1 and $128\times128$ training crops. The learning rate
starts at $3\times10^{-5}$ and decays to $10^{-6}$. The checkpoint used for
test-set evaluation is selected using the held-out validation split. All
numbers reported in the main paper and Table~\ref{tab:supp_published} are
test-set or zero-shot metrics; validation metrics are not reported as
evaluation results. This retraining is a controlled reference under a shared
forward model, target, and scoring code, not a native-protocol ranking against
QuDi or gQIR.

\subsection{Cascaded Multiscale Alignment}
\label{sec:supp_cascade}

The cascading variant applies deformable alignment coarse-to-fine at
$H/8\rightarrow H/4\rightarrow H/2$. Each non-center frame predicts DCNv2
offsets and modulation masks from its features concatenated with the
center-frame features. The $H/8$ offsets initialize the cascade; at $H/4$ and
$H/2$, the preceding offsets are bilinearly upsampled, multiplied by two, and
refined by a predicted residual. The offset-prediction output layers are
zero-initialized.

At $H/2$, each SPAD frame is transformed as
$Y_t=\operatorname{PixelUnshuffle}_2(\mathrm{SPAD}_t)$ and
$R_t=\operatorname{Conv}_{1\times1}(Y_t)$, where the bias-free projection maps
the four channels of $Y_t$ to $c_1$ channels. The DCN samples $R_t$, while its
offsets and masks are predicted from the encoder skip features
$[s_{1,t};s_{1,c}]$ with the propagated $H/4$ offset prior. The aligned
$R_t$ tensors are temporally fused, added to the center representation $R_c$,
and gated with the center skip $s_{1,c}$. For $T_b=11$ and base width 32, the
complete cascade has measured totals of 5.53M parameters and 44.2 GFLOPs.

\subsection{CMOS Guide Simulation and Color Training}
\label{sec:supp_cmos_protocol}
The heterogeneous sensing experiment uses synchronized, co-registered, and
radiometrically calibrated channels. The broadband SPAD and RGGB-CMOS
receive independent \emph{full-flux} scene measurements from separate
apertures; no beam splitter divides the incident photons. As a result,
the added CMOS guide increases the total photon and sensor budget relative
to a standalone RGGB-SPAD pathway. No equal-total-photon or
RGGB-SPAD-plus-guide control is reported. For an odd guide window $T_c$, let
$\mathcal W_c(T_c)$ denote the $T_c$ clean RGB frames centered on the SPAD
reconstruction time. The ideal integrated RGGB photoelectron image is
\begin{equation}
\begin{aligned}
 E_c(\mathbf{x};T_c)&=M_{\mathrm{RGGB}}(\mathbf{x})
 \sum_{\tau\in\mathcal W_c(T_c)}
 \alpha_t x^{\lin}_\tau(\mathbf{x}).
\end{aligned}
\label{eq:supp_cmos_electrons}
\end{equation}
Here $M_{\mathrm{RGGB}}$ applies the calibrated CFA response. The complete
Poisson--Gaussian and quantization model used to generate the CMOS guide is
\begin{equation}
\begin{aligned}
 N_c(\mathbf{x};T_c)&\sim
 \operatorname{Poisson}\!\left(E_c(\mathbf{x};T_c)\right),\\
 \eta_r(\mathbf{x})&\sim\mathcal N(0,\sigma_r^2),
 \qquad \sigma_r=2,\\
 \widetilde Y_c(\mathbf{x};T_c)&=
 \operatorname{clip}\!\left(
 N_c(\mathbf{x};T_c)+\eta_r(\mathbf{x}),0,E_{\mathrm{sat}}
 \right),\\
 Y_c^{\mathrm{CMOS}}(\mathbf{x};T_c)&=
 Q_8\!\left(
 \widetilde Y_c(\mathbf{x};T_c)/E_{\mathrm{sat}}
 \right),\\
 Q_8(z)&=\frac{1}{255}\operatorname{round}(255z).
\end{aligned}
\label{eq:supp_cmos_poisson_gaussian}
\end{equation}
All electron-valued quantities in Eq.~\ref{eq:supp_cmos_poisson_gaussian}
are expressed in electrons. The Poisson draw models shot noise, $\eta_r$ is
independent zero-mean read noise with $2$ e$^-$ RMS, and $E_{\mathrm{sat}}$ is the calibrated full-scale electron count used
for clipping and ADC normalization. Equation~\ref{eq:supp_cmos_poisson_gaussian}
therefore produces a normalized 8-bit mosaicked observation in $[0,1]$; its
four Bayer phases are then packed into RGGB channels before being passed to the
network. Noise is sampled independently across pixels and independently of the
SPAD measurement conditional on the clean scene. Increasing $T_c$ raises the
expected photoelectron count and reduces relative shot/read noise, but it also
integrates scene motion and can mix chromaticity across boundaries.

The RGGB-SPAD comparison applies the same calibrated CFA response and spatial
sampling before the accumulated-Bernoulli measurement, then reconstructs from
the resulting color-filtered few-bit burst. The broadband-SPAD pathway omits
the CFA and measures the achromatic sum. These simulations isolate the
end-system effect of attenuation, spatial subsampling, demosaicking, and
reconstruction; they are not a detector-by-detector hardware benchmark.

For \ours{}, the pretrained $H/8$ broadband intensity network is frozen
throughout the $T_c$ sweep. At each tested $T_c$, a \emph{new chromaticity
network is trained separately} on guides generated with that integration
window. This NAFNet-shaped network consumes the frozen photon-domain
intensity estimate and the packed CMOS guide and predicts three chromaticity
logits.
A softmax gives $\hat q(\mathbf{x})\in\Delta^2$, after which
\begin{equation}
 \hat X_{\mathrm{phot}}(\mathbf{x})=\hat S^{\mathrm{phot}}(\mathbf{x})\hat q(\mathbf{x}).
\end{equation}
The color network is trained against
$X_{\mathrm{phot}}=\alpha_t x^{\lin}_{\mathrm{ctr}}$ with a Charbonnier loss;
the intensity network remains frozen. The direct-RGB control in
Sec.~\ref{sec:supp_direct_rgb} uses the same inputs, training schedule, and
target but predicts the three photon-domain channels directly.

\section{Statistical Significance of the Reported Orderings}
\label{sec:supp_stats}

This section documents the paired bootstrap behind the confidence
intervals quoted for the support and sensing analyses in the main paper and collects the
full comparison table. The question these intervals answer is whether the
orderings in \mtab{tab:stage1} and \mfig{fig:design_curves}b could plausibly be artifacts
of the particular 31-scene test draw; the caveat in
Sec.~\ref{sec:supp_stats_caveats} states what they do \emph{not} answer.

\subsection{Procedure}
\label{sec:supp_stats_proc}
For each model we first compute a per-scene PSNR as the mean over that
scene's sliding evaluation windows (sRGB domain, identical scoring code
across models), yielding one value per model per test scene ($n{=}31$).
For a comparison between models $A$ and $B$ we form the per-scene paired
differences $\delta_i=\mathrm{PSNR}_A(i)-\mathrm{PSNR}_B(i)$. Pairing is
essential: scene difficulty varies far more than model gaps, and the
shared scene effect cancels in the difference, tightening the interval.
We then draw $20{,}000$ bootstrap resamples of the 31 scenes with
replacement, compute the mean of $\delta$ under each resample, and report
the $2.5$th--$97.5$th percentile interval of the resampled means together
with the fraction of resamples in which the mean difference is positive.
All comparisons use a fixed random seed for reproducibility.

\subsection{Evaluation and Aggregation}
\label{sec:supp_stats_notes}
Every compact reconstruction model predicts a nonnegative photon-domain
center frame. Because $S_t=R_t^{\lin}+G_t^{\lin}+B_t^{\lin}\in[0,3]$, the monochrome pathway returns its predicted photon-domain channel sum to normalized linear grayscale and gamma-$2.2$ sRGB using the burst-shared gain $\alpha_t$,
\begin{equation}
\begin{aligned}
 \hat I_{\mathrm{gray}}^{\lin}(\mathbf{x})
 &=\operatorname{clip}\!\left(\hat S^{\mathrm{phot}}(\mathbf{x})/(3\alpha_t),0,1\right),\\
 \hat I_{\mathrm{gray}}^{\mathrm{sRGB}}(\mathbf{x})
 &=\left(\hat I_{\mathrm{gray}}^{\lin}(\mathbf{x})\right)^{1/2.2},
\end{aligned}
\end{equation}
and is scored against $I_{\mathrm{gray}}^{\mathrm{sRGB}}(\mathbf{x})=(S_{\mathrm{ctr}}(\mathbf{x})/3)^{1/2.2}$. For RGB systems each linear channel lies in $[0,1]$, so the analogous inversion divides by $\alpha_t$ alone:
\begin{equation}
\begin{aligned}
\hat x^{\lin}_{\mathrm{RGB}}(\mathbf{x})
 &=\operatorname{clip}\!\left(
 \hat X_{\mathrm{phot}}(\mathbf{x})/\alpha_t,0,1\right),\\
\hat x_{\mathrm{sRGB}}(\mathbf{x})
 &=\left(\hat x^{\lin}_{\mathrm{RGB}}(\mathbf{x})\right)^{1/2.2}.
\end{aligned}
\end{equation}
The clean RGB target is transformed by the same gamma-$2.2$ convention. PSNR,
SSIM, and the reported LPIPS values are computed in this returned,
gamma-encoded scene domain (training-time validation uses a separate 99th-percentile display normalization; all reported test metrics use the exact exposure-inverted evaluator above). The gain $\alpha_t$ is known in the controlled
simulation because it is set from clean burst statistics; deployment would
require estimating it from measurements, as discussed in
Sec.~\ref{sec:supp_exposure_identifiability}.

I2-2000FPS is evaluated on every valid sliding $T_b{=}11$ window and scores the
center frame. ``Window-pooled'' values pool all valid center-window scores
before averaging, which gives longer sequences proportionally more weight.
For statistical comparisons we first average all valid windows within each
scene and then form paired scene differences, so every one of the 31 test
scenes has equal weight. The two aggregations preserve every reported ordering, but a paired mean difference can differ from the subtraction of two window-pooled cells by up to about $0.2$\,dB (e.g., $T_c{=}3$ versus $T_c{=}11$). X4K1000FPS is evaluated
zero-shot by overlapping $1024\times1024$ tiles with midpoint blending; tile
predictions are blended before the image-level metrics are computed.

The confidence intervals in this appendix are PSNR intervals unless stated
otherwise. SSIM follows the same ordering for every claim-bearing comparison.
For aggregate comparisons, LPIPS is reported as a pooled metric because the
retained per-scene logs were not generated under one common window protocol
across all exploratory runs; we do not attach a paired interval to
incompatible logs. The per-scene LPIPS values quoted for the two displayed
failure cases are descriptive outputs from the final evaluator and are not
used for paired inference.

\subsection{Results}
\label{sec:supp_stats_results}
Table~\ref{tab:supp_boot} reports the depth and guide-window comparisons
used for the main claims, including adjacent pairs of the two sweeps. All
comparisons use the first training run, matching \mtab{tab:stage1}. The
$H/4$--$H/8$ bracket exceeds both the coarse ($H/16$) and fine ($H/2$)
depths with intervals well clear of zero. The guide-window optimum at
$T_c{=}3$ exceeds both the shot-limited ($T_c{=}1$) and smear-limited
($T_c{=}11$) extremes; the difference from the adjacent $T_c{=}5$ setting
is smaller but remains positive. Within the depth bracket, the
$H/8$--$H/4$ difference is an order of magnitude smaller than the
bracket-versus-coarse gaps and reverses under the second training seed
(Tables~\ref{tab:supp_seed} and~\ref{tab:supp_seed_x4k}), which is why the main paper treats the bracket,
not a single depth, as the optimum. The flow-guidance comparison is restated
with the replication results in Sec.~\ref{sec:supp_seed}.

\begin{table}[ht]
\centering
\begin{tabular}{@{}lcc@{}}
\toprule
Comparison & $\Delta$ [95\% CI] & $P(\Delta{>}0)$\\
\midrule
$H/8-H/16$        & $+0.52\;[+0.41,+0.62]$ & $>0.999$\\
$H/4-H/16$        & $+0.44\;[+0.31,+0.58]$ & $>0.999$\\
$H/8-H/2$         & $+0.33\;[+0.24,+0.43]$ & $>0.999$\\
$H/4-H/2$         & $+0.26\;[+0.20,+0.33]$ & $>0.999$\\
$H/8-H/4$         & $+0.07\;[+0.02,+0.13]$ & $0.997$\\
$H/8 - \text{no alignment}$ & $+0.71\;[+0.60,+0.81]$ & $>0.999$\\
\midrule
$T_c{=}3-T_c{=}1$  & $+0.76\;[+0.50,+1.04]$ & $>0.999$\\
$T_c{=}3-T_c{=}5$  & $+0.26\;[+0.02,+0.54]$ & $0.987$\\
$T_c{=}3-T_c{=}11$ & $+0.86\;[+0.32,+1.54]$ & $>0.999$\\
\bottomrule
\end{tabular}

\caption{Paired scene bootstrap for key PSNR orderings.
I2-2000FPS, 31 test scenes, $20{,}000$ resamples, percentile method.
The middle column reports the mean paired difference and 95\% confidence
interval in dB. Depth rows use the first-run monochrome Stage 1 models from
\mtab{tab:stage1}; $T_c$ rows use the \ours{} sweep in \mfig{fig:design_curves}b.}
\label{tab:supp_boot}
\end{table}

\subsection{Caveats}
\label{sec:supp_stats_caveats}
Scene-resampling intervals quantify sensitivity to the composition of the
test set; they do not quantify training stochasticity (weight
initialization, data order, simulated photon draws during training), since
each interval in Table~\ref{tab:supp_boot} is computed from a single
training run per model. Three replications complement the intervals.
First, the four depth models and the SPyNet-guided branch were retrained
once under a different random seed (Tables~\ref{tab:supp_seed} and~\ref{tab:supp_seed_x4k}). The reseeded
run reproduces the bracket-versus-extremes orderings on both datasets and the
zero-shot advantage of $H/8$, while reversing the small within-bracket
difference on I2-2000FPS. Second, the recurrence of the same $H/4$--$H/8$
bracket on the independently trained RGGB-SPAD pathway
(Table~\ref{tab:supp_bayer}) replicates the depth ordering under changed
training conditions and photon statistics. Third, the RAFT-small variants
(Tables~\ref{tab:supp_seed} and~\ref{tab:supp_seed_x4k}) extend the no-improvement result for explicit
quanta-domain flow to a different flow architecture. The reseeded
models are reported as point
metrics; paired per-scene intervals were computed only for the first
training run, and the intervals in Table~\ref{tab:supp_boot} therefore
refer to that run. Consistent with this, the main paper
treats the small within-bracket difference as a plateau and does not
rank the two depths, and reports significance only for the bracket-versus-extremes
and interior-optimum comparisons that carry the claims.

\section{Additional Experiments}
\label{sec:supp_tables}

The main paper summarizes several sets of numbers as curves or prose for
readability. They are tabulated here in full.

\subsection{Published Results Under Original Protocols}
Table~\ref{tab:supp_published} lists the quality values for QBP+BM3D
\cite{ma2020qbp}, QUIVER~\cite{chennuri2024quiver},
QuDi~\cite{chennuri2025qudi}, and gQIR~\cite{gqir2026} on I2-2000FPS and
X4K1000FPS. These prior results are \emph{not} comparable to \mtab{tab:stage1}: each uses its own forward model, target convention, split, and
scoring code, and gQIR reports at its native $3.5$ PPP, while the matched protocol uses
$3.25$ PPP. They are included only as context. The protocol-matched rows are
repeated from \mtab{tab:stage1} to make the protocol boundary explicit;
only those rows support within-protocol comparison. The cascading variant applies deformable alignment coarse-to-fine at
$H/8\rightarrow H/4\rightarrow H/2$; its architecture is specified in
Sec.~\ref{sec:supp_cascade}.

\begin{table}[ht]
\centering
\begin{tabular}{@{}lcccc@{}}
\toprule
& \multicolumn{2}{c}{I2-2000FPS} & \multicolumn{2}{c}{X4K1000FPS}\\
\cmidrule(lr){2-3}\cmidrule(l){4-5}
Method & PSNR & SSIM & PSNR & SSIM\\
\midrule
QBP + BM3D & 21.54 & 0.703 & 17.97 & 0.512\\
QUIVER & 26.21 & 0.790 & 21.87 & 0.652\\
QuDi & 28.64 & 0.811 & -- & --\\
gQIR (3.5 PPP) & 30.81 & 0.868 & -- & --\\
\midrule
QUIVER (retrained) & 30.68 & 0.895 & 24.72 & 0.888\\
DCN at $H/8$ (ours) & 37.14 & 0.924 & 36.89 & 0.929\\
Cascading DCN & \textbf{37.34} & \textbf{0.927} &
\textbf{37.03} & \textbf{0.931}\\
\bottomrule
\end{tabular}

\caption{Quality results under original protocols (context only).
PSNR/SSIM are shown for I2-2000FPS and X4K1000FPS. Prior published rows are
not comparable to the protocol-matched rows; see text. gQIR uses its native
$3.5$-PPP setting.}
\label{tab:supp_published}
\end{table}

\subsection{Released gQIR Checkpoint}
\label{sec:supp_gqir_transfer}
The gQIR row in \mtab{tab:sensing} is a released-checkpoint diagnostic,
not a protocol-matched architecture comparison. The released color checkpoint
is evaluated with its published $3.5$-PPP convention and perceptual training
objective at native $512\times1024$ resolution on all 31 I2-2000FPS test
scenes. No retraining is performed under our forward model.

The checkpoint output exhibits a scene-dependent radiometric mismatch. To
separate that mismatch from residual structural error, the diagnostic fits one
affine map per scene,
\begin{equation}
\begin{aligned}
(a_s,b_s)
 &=\arg\min_{a,b}\sum_{\mathbf{x}}
 \left\|a\hat x_s(\mathbf{x})+b-x_s(\mathbf{x})\right\|_2^2,\\
\hat x^{\mathrm{aff}}_s
 &=\operatorname{clip}(a_s\hat x_s+b_s,0,1),
\end{aligned}
\end{equation}
using the clean target. This calibration is oracle and is unavailable in a
deployable reconstruction system. The fitted gain spans $0.52$--$1.68$ across
scenes and has mean approximately $0.95$, confirming that one global output
scale does not explain the transfer mismatch.

\begin{table}[ht]
\centering
\small
\begin{tabularx}{\columnwidth}{@{}Yccc@{}}
\toprule
Evaluation & PSNR\,$\up$ & SSIM\,$\up$ & LPIPS\,$\down$\\
\midrule
Raw released checkpoint & 19.82 & 0.785 & --\\
Scene-wise affine (\mtabshort{tab:sensing}) & 31.15 & 0.829 & 0.208\\
\bottomrule
\end{tabularx}
\caption{Raw and calibrated gQIR transfer scores. The affine row is
reported in \mtab{tab:sensing} as a generative-prior diagnostic. LPIPS was
retained under the final affine-aligned evaluator; a protocol-matched raw LPIPS
log was not retained and is therefore not inferred here.}
\label{tab:supp_gqir_transfer}
\end{table}

The raw-to-affine improvement in Table~\ref{tab:supp_gqir_transfer} shows that radiometric transfer accounts for a
large part of the released checkpoint's error, but the aligned result still
trails the matched distortion-oriented systems in PSNR and SSIM. Conversely,
its LPIPS is better than the RGGB-SPAD baseline, which motivates the main
paper's qualitative comparison between perceptual sharpness and
measurement-constrained geometry. Because both the exposure convention and
training objective differ, these values do not estimate the performance gQIR
would obtain after protocol-matched retraining.

\subsection{RGGB-SPAD Depth Ablation}
Table~\ref{tab:supp_bayer} gives the full RGGB-SPAD depth ablation
summarized in the support analysis of the main paper. The independently
trained pathway reproduces the $H/4$--$H/8$ PSNR bracket under different
spectral transmission, spatial sampling, and channel statistics; SSIM is tied
at $0.868$ for $H/2$, $H/4$, and $H/8$ at the reported precision. This
recurrence is consistent with the broad information--coherence model, but it
does not establish invariance to flux or bit depth. LPIPS is minimized at
$H/2$, showing a distortion--perception trade-off; the support claim is based
on the distortion metrics modeled by $\widetilde{\mathcal R}(\ell)$.

\begin{table}[ht]
\centering
\begin{tabular}{@{}lccc@{}}
\toprule
Alignment & PSNR\,$\up$ & SSIM\,$\up$ & LPIPS\,$\down$\\
\midrule
No alignment & 33.15 & 0.861 & 0.249\\
DCN at $H/2$ & 33.46 & \textbf{0.868} & \textbf{0.238}\\
DCN at $H/4$ & 33.69 & \textbf{0.868} & 0.240\\
\textbf{DCN at $H/8$} & \textbf{33.72} & \textbf{0.868} & 0.244\\
DCN at $H/16$ & 33.36 & 0.855 & 0.262\\
\bottomrule
\end{tabular}

\caption{RGGB-SPAD depth ablation. Full values summarized in the
support-scale analysis of the main paper. Bold denotes the best value at
the reported precision.}
\label{tab:supp_bayer}
\end{table}

\subsection{CMOS Guide-Window Sweep}
Table~\ref{tab:supp_tc} gives the full guide-window results summarized in
\mfig{fig:design_curves}b ($T_c$ varied; SPAD burst fixed at $T_b{=}11$,
$B{=}7$, $3.25$ PPP/frame; I2-2000FPS). PSNR peaks at $T_c{=}3$ and falls on
either side, while SSIM is also highest at $T_c{=}3$. LPIPS is tied at
$0.190$ for $T_c{=}3$ and $T_c{=}5$ at the reported precision. The combined
ordering is consistent with the predicted noise--smear trade-off, and the
$T_c{=}3$ setting is adopted as the default in \mtab{tab:sensing}. The
direct-RGB head ablation using the same dual-sensor inputs is reported in
Table~\ref{tab:supp_direct_rgb}. Paired bootstrap intervals for the three
guide-window PSNR comparisons that carry the claim are in
Table~\ref{tab:supp_boot}.

\begin{table}[ht]
\centering
\begin{tabular}{@{}cccc@{}}
\toprule
$T_c$ & PSNR\,$\up$ & SSIM\,$\up$ & LPIPS\,$\down$ \\
\midrule
1  & 33.57 & 0.909 & 0.200 \\
\textbf{3}  & \textbf{34.33} & \textbf{0.911} & \textbf{0.190} \\
5  & 34.07 & 0.909 & \textbf{0.190} \\
7  & 33.72 & 0.908 & 0.192 \\
9  & 33.66 & 0.909 & 0.193 \\
11 & 33.64 & 0.907 & 0.193 \\
\bottomrule
\end{tabular}

\caption{CMOS guide-window sweep. Full results for the settings
summarized in \mfig{fig:design_curves}b and \mtab{tab:sensing}. Bold denotes the best value at the reported
precision.}
\label{tab:supp_tc}
\end{table}

\subsection{Direct-RGB Head Ablation}
\label{sec:supp_direct_rgb}
To isolate the effect of the intensity--chromaticity factorization from the
heterogeneous sensing configuration, we train a direct-RGB head at the default
$T_c{=}3$ setting. It consumes the same 11-frame monochrome SPAD burst and
integrated RGGB-CMOS guide as \ours{}, but predicts photon-domain RGB directly
instead of reconstructing $\hat S$ and $\hat q$ and recomposing
$\hat X_{\mathrm{phot}}=\hat S\hat q$. Table~\ref{tab:supp_direct_rgb} shows
that the factorized model improves PSNR by $0.08$\,dB, SSIM by $0.001$, and
LPIPS by $0.002$. The small gap indicates that most of the gain over the
RGGB-SPAD baseline comes from the complementary dual-sensor measurements,
while the factorization provides a modest additional benefit.

\begin{table}[ht]
\centering
\begin{tabular}{@{}lccc@{}}
\toprule
Model & PSNR\,$\up$ & SSIM\,$\up$ & LPIPS\,$\down$ \\
\midrule
Direct-RGB head & 34.25 & 0.910 & 0.192 \\
\ours{} ($\hat S\hat q$) & \textbf{34.33} & \textbf{0.911} & \textbf{0.190} \\
\bottomrule
\end{tabular}

\caption{Direct-RGB head ablation at $T_c{=}3$. Both models consume
the same monochrome SPAD burst and RGGB-CMOS guide; only the output
parameterization differs.}
\label{tab:supp_direct_rgb}
\end{table}

\subsection{Second-Seed Replication}
\label{sec:supp_seed}
Tables~\ref{tab:supp_seed} and~\ref{tab:supp_seed_x4k} give the full numbers behind the seed-stability
statements in the support and flow analyses of the main paper. The four depth models and the
pre-denoiser--SPyNet-guided branch were retrained once under a different
random seed (identical data, forward model, architecture, and schedule);
the two RAFT-small variants were trained once under the second run's
conditions. The reseeded run reproduces the orderings used by the main
claims: on I2-2000FPS, the $H/4$--$H/8$ bracket exceeds $H/2$ and $H/16$;
on zero-shot X4K1000FPS, $H/8$ again gives the strongest depth
(36.82\,dB, SSIM 0.928). The only sign change is the small within-bracket
difference on I2-2000FPS ($H/4$ ahead by 0.04\,dB in the reseeded run,
versus $H/8$ ahead by 0.04\,dB in the first run), confirming the plateau
interpretation.

For the first run, the per-scene paired difference between the
pre-denoiser--SPyNet branch and direct $H/8$ alignment is $-0.04$\,dB
(95\% CI $[-0.10,+0.02]$), supporting the flow analysis of the main paper. In the
reseeded run, the SPyNet-guided result remains within 0.05\,dB of the
$H/4$--$H/8$ bracket in-domain and trails $H/8$ on zero-shot
X4K1000FPS. Neither
RAFT-small variant reaches the direct-alignment bracket on either dataset.
At a matched $H/2$ alignment level, the first-seed SPyNet-guided model
\emph{does} improve I2-2000FPS PSNR by $0.26$\,dB and zero-shot X4K by
$0.30$\,dB over direct $H/2$; the quality--computation comparison instead
favors the best direct $H/8$ configuration.
Removing the pre-denoiser changes RAFT-small from $37.00$ to $36.97$\,dB
on I2-2000FPS and from $36.28$ to $36.41$\,dB on zero-shot X4K1000FPS; this
small, mixed change does not alter the no-improvement conclusion for
explicit quanta-domain flow.

\begin{table}[ht]
\centering
\begin{tabular}{@{}lcc@{}}
\toprule
Model & Run 1 & Run 2\\
\midrule
DCN $H/2$  & 36.88 & 36.93\\
DCN $H/4$  & 37.10 & \textbf{37.15}\\
DCN $H/8$  & \textbf{37.14} & 37.11\\
DCN $H/16$ & 36.54 & 36.51\\
\midrule
PD--SPyNet + DCN & 37.14 & 37.16\\
PD--RAFT-small + DCN & -- & 37.00\\
RAFT-small + DCN (no PD) & -- & 36.97\\
\bottomrule
\end{tabular}

\caption{Second-seed replication on I2-2000FPS. PSNR in dB using
the window-pooled aggregation of \mtab{tab:stage1}. Run~1 is the primary
run and Run~2 is the reseeded training. PD denotes the pre-denoiser. Bold
marks the best value among the four depth rows within each run.}
\label{tab:supp_seed}
\end{table}

\begin{table}[ht]
\centering
\begin{tabular}{@{}lcc@{}}
\toprule
Model & Run 1 & Run 2\\
\midrule
DCN $H/2$  & 36.54 & 36.50\\
DCN $H/4$  & 36.63 & 36.65\\
DCN $H/8$  & \textbf{36.89} & \textbf{36.82}\\
DCN $H/16$ & 36.50 & 36.30\\
\midrule
PD--SPyNet + DCN & 36.84 & 36.76\\
PD--RAFT-small + DCN & -- & 36.28\\
RAFT-small + DCN (no PD) & -- & 36.41\\
\bottomrule
\end{tabular}

\caption{Second-seed replication on zero-shot X4K1000FPS.
Formatting and abbreviations follow Table~\ref{tab:supp_seed}.}
\label{tab:supp_seed_x4k}
\end{table}

\subsection{Complete Depth Sweep at the Reduced-Photon Operating Point}
\label{sec:supp_ppp1}

We evaluate all four alignment depths at $1$ PPP/frame (Table~\ref{tab:supp_depth_flux}) using the same
acquisition model, photon-domain target, architecture family, training
schedule, and evaluator. At $B=7$, the photon-information factor decreases
from $\kappa(3.25,7)\approx2.55$ at the nominal operating point to
$\kappa(1,7)\approx0.93$.

\begin{table}[t]
\centering
\small
\begin{tabular}{@{}lcccc@{}}
\toprule
& \multicolumn{2}{c}{I2-2000FPS}
& \multicolumn{2}{c}{X4K1000FPS}\\
\cmidrule(lr){2-3}\cmidrule(l){4-5}
Alignment & PSNR & SSIM & PSNR & SSIM\\
\midrule
DCN at $H/2$
& 35.14 & 0.8931
& 34.44 & 0.8921\\

DCN at $H/4$
& \textbf{35.39} & \textbf{0.8972}
& 34.84 & 0.8990\\

DCN at $H/8$
& 35.35 & 0.8939
& \textbf{34.88} & \textbf{0.8996}\\

DCN at $H/16$
& 34.96 & 0.8813
& 34.51 & 0.8927\\
\bottomrule
\end{tabular}
\caption{Complete reduced-flux depth sweep at $1$ PPP/frame and
$B=7$. I2-2000FPS is evaluated in-domain and X4K1000FPS zero-shot.
Bold indicates the best value within each dataset and metric.}
\label{tab:supp_depth_flux}
\end{table}

The reduced-flux results preserve the intermediate $H/4$--$H/8$ performance
bracket on both datasets. On I2-2000FPS, $H/4$ exceeds $H/8$ by $0.04$\,dB;
on X4K1000FPS, $H/8$ exceeds $H/4$ by the same $0.04$\,dB and by only
$0.0006$ SSIM. The cross-dataset reversal indicates a plateau rather than a
unique preferred depth.

Both intermediate depths remain stronger than the tested extremes.
On I2-2000FPS, $H/4$ exceeds $H/2$ by $0.25$\,dB and $H/8$ exceeds $H/16$
by $0.39$\,dB. On X4K1000FPS, the corresponding differences are $0.40$ and
$0.37$\,dB. Including $H/4$ shows that reduced photon information preserves a useful intermediate
support range and yields comparable penalties on its fine and coarse sides.

This experiment covers one additional photon operating point and four discrete
alignment depths. It supports the stability of the intermediate bracket, but
does not imply a universal monotonic relationship between photon flux and
preferred alignment resolution.

\subsection{Additional Qualitative Results and Failure Cases}
\label{sec:supp_qualitative}
The qualitative comparisons serve three distinct purposes. First, the
protocol-matched grayscale panel isolates the effect of reconstruction and
alignment while holding the forward model, target, and evaluation transform
fixed. Second, the heterogeneous-sensing success panel illustrates cases in
which the broadband SPAD and integrated CMOS guide contribute complementary
structure and color. Third, the failure panel shows that the guide is not
uniformly beneficial. Within each example, all methods use the same field of
view and the same evaluator-side exposure inversion and display transform.
The printed PSNR values are per-example diagnostics: they help interpret the
shown crops, but the aggregate test-set metrics and paired scene analyses remain
the basis for the quantitative claims.

\begin{figure}[t]
\centering
\includegraphics[width=0.98\columnwidth]{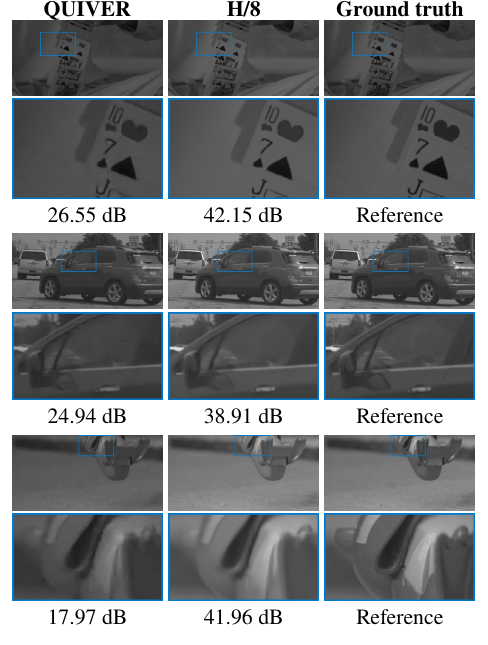}
\caption{Protocol-matched QUIVER and direct-$H/8$ qualitative comparison.
Columns show retrained QUIVER, the compact direct-alignment $H/8$ model, and
the grayscale ground truth. For each of the three examples, the upper row shows
the full field of view and the outlined rectangle identifying the crop displayed
immediately below. Printed PSNR values are per-example scores.}
\label{fig:supp_quiver_qualitative}
\end{figure}

\paragraph{Protocol-matched QUIVER versus direct $H/8$.}
Figure~\ref{fig:supp_quiver_qualitative} compares the protocol-matched
retrained QUIVER baseline with the compact direct-alignment $H/8$ model on three grayscale examples. Each example pairs the full reconstruction with an
outlined crop, allowing the comparison to separate broad radiometric behavior
from local geometry. The selected regions contain repeated symbols, vehicle boundaries, and a difficult articulated structure.

Across the three displayed examples, the printed PSNR advantage of $H/8$ over
QUIVER ranges from $13.97$ to $23.99$\,dB. The crops indicate that the gap is
not explained only by a global output-scale difference. In the repeated-card
example, $H/8$ preserves the separation and orientation of the small symbols.
The vehicle crops likewise retain sharper object boundaries and more coherent
thin contours, while QUIVER produces broader, directionally smeared local
structure. The lowest-scoring QUIVER example shows the same effect most
strongly around the articulated foreground boundary. These cases visually
support the matched-protocol quantitative gap, but they remain illustrative
examples rather than an additional aggregate evaluation.

\begin{figure*}[t]
\centering
\includegraphics[width=0.90\textwidth]{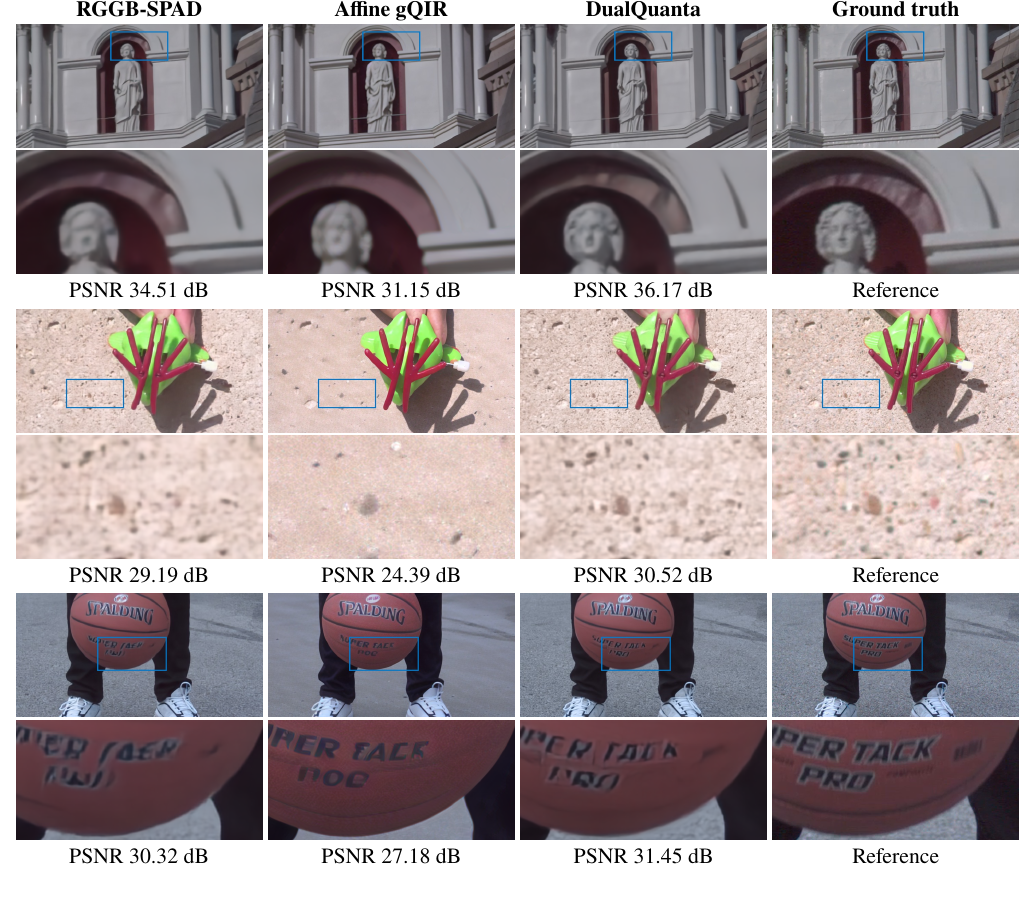}
\caption{Heterogeneous-sensing success cases. Columns show RGGB-SPAD,
affine-aligned gQIR, \ours{}, and ground truth. For each example, the upper
row shows the full field of view and the outlined rectangle identifying the crop
shown immediately below. The printed PSNR values are per-example scores.}
\label{fig:supp_dualquanta_success}
\end{figure*}

\paragraph{Heterogeneous-sensing success cases.}
Figure~\ref{fig:supp_dualquanta_success} next examines where the two sensing
channels behave as intended. The broadband SPAD pathway supplies temporally
resolved achromatic structure, whereas the integrated CMOS guide supplies
chromatic evidence. The three examples cover a face against architectural
structure, narrow colored object boundaries against a textured background,
and lettering on a moving ball.

The displayed scores and crops show a consistent but scene-dependent benefit.
For the architectural example, \ours{} reaches $36.17$\,dB, exceeding
RGGB-SPAD by $1.66$\,dB and affine-aligned gQIR by $5.02$\,dB. The crop retains
more of the statue's facial structure while maintaining the curved boundary
between the figure and the surrounding arch. In the narrow-object example,
\ours{} reaches $30.52$\,dB, compared with $29.19$\,dB for RGGB-SPAD and
$24.39$\,dB for affine-aligned gQIR. Here the main improvement is spatial: the
red and green elements remain more distinctly separated from one another and
from the textured ground. In the ball example, \ours{} reaches $31.45$\,dB,
$1.13$\,dB above RGGB-SPAD and $4.27$\,dB above affine-aligned gQIR, while the
crop preserves more legible lettering and a cleaner transition between the
printed text and the ball surface.

These examples are consistent with the intended division of sensing roles.
The broadband channel anchors fine achromatic geometry that would otherwise be
attenuated and spatially subsampled by the RGGB filter, while the guide adds
color when its integrated observation remains spatially coherent with that
geometry. The examples do not imply that the guide independently recovers all
fine structure; rather, they show cases in which its chromatic information can
be fused without displacing or smoothing the structure already supported by
the broadband measurement.

\paragraph{Heterogeneous-sensing failure cases.}

\begin{figure*}[t]
\centering
\includegraphics[width=0.90\textwidth]{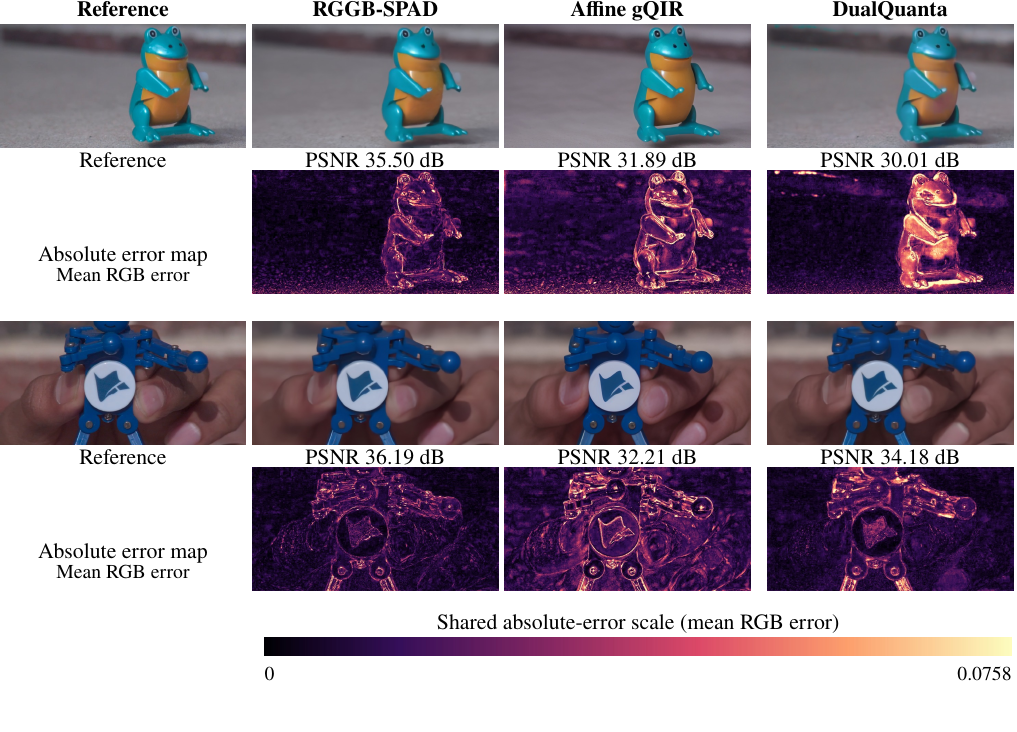}
\caption{Heterogeneous-sensing failure cases selected according to PSNR. The
panel order is ground truth, RGGB-SPAD, affine-aligned gQIR, and \ours{}. In
both examples, the additional color guide does not produce the highest PSNR,
while LPIPS gives a mixed ordering as discussed in the text. The lower row
associated with each scene shows a local-detail diagnostic.
Printed PSNR values are per-example scores.}
\label{fig:supp_dualquanta_failure}
\end{figure*}

Figure~\ref{fig:supp_dualquanta_failure} contains the two retained
PSNR-selected counterexamples. In both scenes, RGGB-SPAD has the highest
printed PSNR, so the additional color guide does not improve this
distortion-oriented score. LPIPS gives a more mixed ordering, however,
indicating that the cases should not be interpreted as uniform failures
across all measures. The first example is a smooth, strongly colored toy with
saturated or near-saturated regions. The second is a compact mechanical object
whose circular emblem, thin boundaries, and small internal structures are
sensitive to local color and registration errors. The diagnostic rows beneath
the reconstructions localize the regions where the methods differ most
strongly.

In the first failure case, RGGB-SPAD reaches $35.50$\,dB, compared with
$31.89$\,dB for affine-aligned gQIR and $30.01$\,dB for \ours{}. Thus,
RGGB-SPAD exceeds \ours{} by $5.49$\,dB, and affine-aligned gQIR is
$1.88$\,dB higher. The per-scene LPIPS values, for which lower is
better, also place \ours{} last, although the two comparison methods exchange
order: affine-aligned gQIR obtains $0.1143$, RGGB-SPAD obtains $0.1273$, and
\ours{} obtains $0.1423$. The local diagnostic
emphasizes the toy's external contour and internal color transitions. The
dual-sensor reconstruction retains a recognizable boundary, but differences
in the smooth interior regions and high-contrast edges contribute to a larger
full-image error than in the color-filtered SPAD reconstruction.

The second failure case is less severe and shows a disagreement between the
two metrics. RGGB-SPAD reaches $36.19$\,dB, \ours{} reaches $34.18$\,dB, and
affine-aligned gQIR reaches $32.21$\,dB. \ours{} therefore remains
$1.97$\,dB above gQIR but trails RGGB-SPAD by $2.01$\,dB. In LPIPS, however,
\ours{} obtains $0.1388$, slightly below the RGGB-SPAD value of $0.1420$,
while affine-aligned gQIR obtains the lowest value at $0.1322$. The example is
therefore a failure relative to RGGB-SPAD in PSNR, but not uniformly across
distortion-oriented and perceptual measures. The diagnostic concentrates
around the circular emblem, thin mechanical boundaries, and small internal
parts. This suggests that the guide can remain competitive in perceptual
similarity while failing to match the pixel-level fidelity of a direct
color-filtered photon measurement on a particular scene.

The two retained cases support a narrow interpretation. They concern compact, strongly colored objects for which
small radiometric shifts or boundary inconsistencies can affect a substantial
fraction of the object region. Several mechanisms could contribute, including
guide shot or read noise, temporal integration across motion, Bayer spatial
subsampling, and chromatic mixing near boundaries. The
images and per-scene metrics do not by themselves determine which mechanism
is dominant. The examples instead motivate the intermediate guide-window
sweep and the use of a frozen broadband structural pathway, without
establishing a separate causal explanation.

Taken together, the qualitative panels refine the
measurement-versus-prior interpretation. Direct $H/8$ alignment preserves
grayscale geometry more faithfully than the matched QUIVER baseline in the
displayed examples. In the color setting, the complementary guide appears
most useful when its chromatic observation remains consistent with the
high-rate broadband geometry. Its benefit may diminish when integration,
noise, saturation, or boundary chromatic mixing reduce that consistency.
The coexistence of success cases and PSNR-selected failure cases is compatible
with the observed interior $T_c{=}3$ optimum. These examples are primarily
interpretive and are not used as a separately selected quantitative ranking.

\section{Offset Allocation, Complete Controls, and Alignment Value}
\label{sec:supp_offset_control}

This section supplies the construction details, complete comparison summaries,
decile handling, qualitative support visualizations, and scene-level analysis
referenced in the main paper. Clean RGB and clean-input RAFT are used only
to construct offline diagnostics; they are unavailable to the network during
training and inference.

\begin{figure*}[t]
\centering
\includegraphics[width=0.98\textwidth]{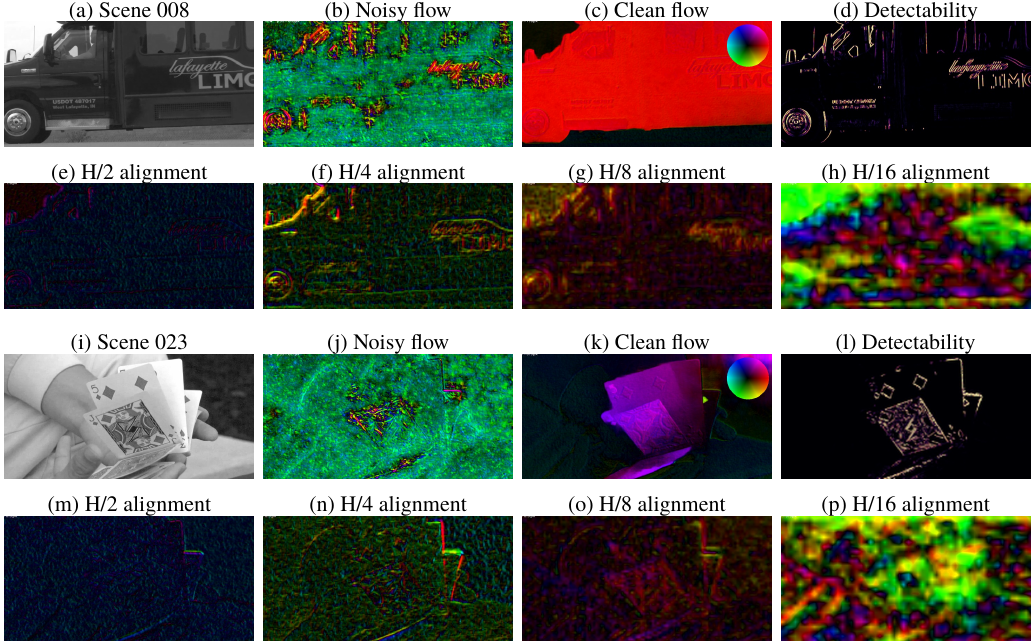}
\caption{Qualitative relation among photon-limited flow, alignment
 detectability, and alignment support. Scenes 008 and 023 are shown in separate
 two-row groups. For each scene, the first row contains the grayscale scene,
 flow estimated from noisy quanta measurements, the clean-input flow reference,
 and the $\Dal$ map. The second row shows the alignment-response
 visualizations at $H/2$, $H/4$, $H/8$, and $H/16$. Detectability concentrates
 on moving high-contrast structure; the intermediate supports remain localized
 to informative boundaries, whereas the finest response is fragmented and the
 coarsest response is spatially diffuse. The figure is interpreted through
 spatial localization rather than absolute cross-panel color magnitude.}
\label{fig:supp_alignment_evidence_examples}
\end{figure*}

\begin{table}[t]
\centering
\small
\begin{tabular}{@{}lcc@{}}
\toprule
Diagnostic map & Spearman $\rho$ & 95\% CI\\
\midrule
Gradient energy $\|\nabla\lambda\|^2$ & 0.4071 & [0.3477, 0.4634]\\
Relative contrast $c^2$ & 0.4351 & [0.3886, 0.4798]\\
Displacement only $d_n^2$ & 0.215 & [0.1566, 0.2742]\\
Geometry $(c d_n)^2$ & 0.4663 & [0.4230, 0.5100]\\
Full $\Dal$ & \textbf{0.4802} & \textbf{[0.4291, 0.5304]}\\
Within-pair shuffled $\Dal$ & 0.0002 & [$-0.0010$, 0.0014]\\
\bottomrule
\end{tabular}
\caption{$H/8$ spatial-correlation controls. Values aggregate ten
neighbor pairs within each scene before cross-scene inference.}
\label{tab:supp_offset_corr}
\end{table}

\begin{table*}[t]
\centering

{\small

\begin{tabular}{@{}lccccc@{}}
\toprule
Method & D1 & D2 & D3 & D4 & D5 \\
\midrule
DCN $H/2$
& \shortstack{0.751\\\mbox{[0.689, 0.813]}}
& \shortstack{0.748\\\mbox{[0.702, 0.795]}}
& \shortstack{0.773\\\mbox{[0.733, 0.814]}}
& \shortstack{0.789\\\mbox{[0.755, 0.825]}}
& \shortstack{0.817\\\mbox{[0.788, 0.847]}} \\

DCN $H/4$
& \shortstack{0.606\\\mbox{[0.505, 0.732]}}
& \shortstack{0.576\\\mbox{[0.519, 0.636]}}
& \shortstack{0.599\\\mbox{[0.548, 0.654]}}
& \shortstack{0.629\\\mbox{[0.581, 0.679]}}
& \shortstack{0.676\\\mbox{[0.626, 0.729]}} \\

DCN $H/8$
& \shortstack{0.613\\\mbox{[0.529, 0.710]}}
& \shortstack{0.613\\\mbox{[0.555, 0.673]}}
& \shortstack{0.658\\\mbox{[0.601, 0.714]}}
& \shortstack{0.670\\\mbox{[0.614, 0.726]}}
& \shortstack{0.708\\\mbox{[0.656, 0.762]}} \\

DCN $H/16$
& \shortstack{0.732\\\mbox{[0.630, 0.839]}}
& \shortstack{0.657\\\mbox{[0.590, 0.725]}}
& \shortstack{0.662\\\mbox{[0.597, 0.727]}}
& \shortstack{0.662\\\mbox{[0.606, 0.717]}}
& \shortstack{0.717\\\mbox{[0.668, 0.764]}} \\

SPyNet $H/2$
& \shortstack{0.875\\\mbox{[0.840, 0.907]}}
& \shortstack{0.887\\\mbox{[0.858, 0.913]}}
& \shortstack{0.900\\\mbox{[0.876, 0.922]}}
& \shortstack{0.911\\\mbox{[0.890, 0.930]}}
& \shortstack{0.926\\\mbox{[0.909, 0.942]}} \\
\bottomrule
\end{tabular}

\par\smallskip

\begin{tabular}{@{}lccccc@{}}
\toprule
Method & D6 & D7 & D8 & D9 & D10 \\
\midrule
DCN $H/2$
& \shortstack{0.860\\\mbox{[0.831, 0.891]}}
& \shortstack{0.913\\\mbox{[0.885, 0.940]}}
& \shortstack{0.998\\\mbox{[0.965, 1.033]}}
& \shortstack{1.188\\\mbox{[1.125, 1.256]}}
& \shortstack{2.153\\\mbox{[1.969, 2.336]}} \\

DCN $H/4$
& \shortstack{0.730\\\mbox{[0.684, 0.775]}}
& \shortstack{0.809\\\mbox{[0.764, 0.853]}}
& \shortstack{0.978\\\mbox{[0.912, 1.053]}}
& \shortstack{1.323\\\mbox{[1.228, 1.426]}}
& \shortstack{3.073\\\mbox{[2.784, 3.362]}} \\

DCN $H/8$
& \shortstack{0.759\\\mbox{[0.705, 0.813]}}
& \shortstack{0.830\\\mbox{[0.777, 0.881]}}
& \shortstack{0.985\\\mbox{[0.924, 1.050]}}
& \shortstack{1.340\\\mbox{[1.234, 1.452]}}
& \shortstack{2.822\\\mbox{[2.518, 3.127]}} \\

DCN $H/16$
& \shortstack{0.800\\\mbox{[0.744, 0.855]}}
& \shortstack{0.899\\\mbox{[0.831, 0.969]}}
& \shortstack{1.076\\\mbox{[0.996, 1.157]}}
& \shortstack{1.448\\\mbox{[1.339, 1.565]}}
& \shortstack{2.347\\\mbox{[2.080, 2.637]}} \\

SPyNet $H/2$
& \shortstack{0.948\\\mbox{[0.933, 0.962]}}
& \shortstack{0.973\\\mbox{[0.960, 0.985]}}
& \shortstack{1.009\\\mbox{[0.994, 1.025]}}
& \shortstack{1.091\\\mbox{[1.056, 1.135]}}
& \shortstack{1.478\\\mbox{[1.386, 1.573]}} \\
\bottomrule
\end{tabular}
}

\caption{Complete offset-energy enrichment by alignment-detectability
  decile. Each entry reports the pooled mean enrichment, with the
  scene-bootstrap 95\% confidence interval below it. Statistics use
  31 scenes and 20,000 bootstrap resamples over scene-level means.
  SPyNet $H/2$ denotes the final SPyNet-guided deformable offset,
  including the SPyNet prior and learned DCN residual rather than raw
  SPyNet optical flow.}
\label{tab:complete_decile_enrichment}
\end{table*}

\subsection{Temporal Pairs and Operating Point}
For each of the 31 I2-2000FPS test scenes, the analysis uses an 11-frame burst
with frame~6 as the center and aligns each of the other ten frames to that
center. A frozen clean-input RAFT model supplies a displacement reference for
each neighbor-to-center pair. RAFT is not treated as ground-truth flow; it is
an informative-observation diagnostic used to define normal displacement.
The corresponding DCNv2 tensor is the set of offsets used to sample that
neighbor's feature map onto the center grid. All network tensors come from the
first training run in \mtab{tab:stage1} and use $B{=}7$ with
per-burst normalization to $3.25$ PPP/frame.

\subsection{Computing Pairwise Detectability}
Stored RGB frames are interpreted as gamma-$2.2$ encoded. For neighbor frame
$t$ and pixel $\mathbf{x}$,
\begin{equation}
\begin{aligned}
 x_t^{\lin}(\mathbf{x})&=\operatorname{clip}(x_t(\mathbf{x}),0,1)^{2.2},\\
 S_t(\mathbf{x})&=R_t^{\lin}(\mathbf{x})+G_t^{\lin}(\mathbf{x})+B_t^{\lin}(\mathbf{x}).
\end{aligned}
\end{equation}
The burst-shared scale is
\begin{equation}
 \alpha=\frac{3.25}{T_b^{-1}\sum_{\tau=1}^{T_b}
 \mathbb E_{\mathbf{x}}[S_\tau(\mathbf{x})]},
 \qquad \lambda_t(\mathbf{x})=\alpha S_t(\mathbf{x}).
\end{equation}
Spatial derivatives use horizontal and vertical Sobel filters divided by
$8$:
\begin{equation}
\begin{aligned}
 g_x&=\operatorname{Sobel}_x(\lambda_t)/8,
 &g_y&=\operatorname{Sobel}_y(\lambda_t)/8,\\
 g&=\sqrt{g_x^2+g_y^2},
 &c&=\frac{g}{\lambda_t+\epsilon},\qquad \epsilon=10^{-8}.
\end{aligned}
\end{equation}
Let $\mathbf u_{t\rightarrow c}=(u,v)^\top$ be the clean-input RAFT
neighbor-to-center displacement. The normal displacement and diagnostic maps
are
\begin{equation}
\begin{aligned}
 d_n(\mathbf{x})&=\frac{u(\mathbf{x})g_x(\mathbf{x})+v(\mathbf{x})g_y(\mathbf{x})}{g(\mathbf{x})+\epsilon},\\
 M_{\nabla}(\mathbf{x})&=g(\mathbf{x})^2,\\
 M_c(\mathbf{x})&=c(\mathbf{x})^2,\\
 M_{\mathrm{geom}}(\mathbf{x})&=(c(\mathbf{x})d_n(\mathbf{x}))^2,\\
 \kappa(\lambda_t(\mathbf{x}),B)&=
 \frac{\lambda_t(\mathbf{x})^2}{B\left(e^{\lambda_t(\mathbf{x})/B}-1\right)},\\
 \Dal(\mathbf{x})&=M_{\mathrm{geom}}(\mathbf{x})\kappa(\lambda_t(\mathbf{x}),B).
\end{aligned}
\label{eq:supp_dalign_map}
\end{equation}
The implementation evaluates the denominator with \texttt{expm1} and floors
it at $10^{-12}$ for numerical stability. Quantitative values are not log
transformed, percentile clipped, or display normalized. Each full-resolution
map is reduced to the native $H/s$ DCN grid by area-equivalent mean pooling.

\subsection{DCN Offset Energy}
\label{sec:supp_offset_energy}
The DCNv2 layer uses eight deformable groups and a $3\times3$ kernel, giving
$8\times9=72$ two-dimensional sampling vectors at each spatial location. For
pair $(s,t)$ and native-grid location $x$, define
\begin{equation}
\begin{aligned}
 E_{s,t}(x)&=\frac{1}{72}\sum_{j=1}^{72}
 \left(\Delta x_{j,s,t}(x)^2+\Delta y_{j,s,t}(x)^2\right),\\
 \widetilde E_{s,t}(x)&=\frac{E_{s,t}(x)}
 {\mathbb E_x[E_{s,t}(x)]},
 \qquad \mathbb E_x[\widetilde E_{s,t}(x)]=1.
\end{aligned}
\label{eq:supp_offset_energy}
\end{equation}
This quantity measures sampling reallocation, not optical-flow endpoint error.
Pairwise normalization prevents neighbors or scenes with larger global motion
from dominating. An enrichment of $2$ means twice the pair-average offset
energy.

\subsection{Qualitative Alignment Responses Across Support}
Figure~\ref{fig:supp_alignment_evidence_examples} places the offline motion
and detectability diagnostics beside scale-specific alignment visualizations
for two representative scenes. The flow estimated from noisy quanta inputs is
spatially fragmented, whereas the clean-input flow reference recovers coherent
object-scale motion. The $\Dal$ maps are sparse by construction: their strongest
responses occur on moving, high-contrast boundaries and distinctive internal
structure, while smooth or weakly textured regions provide little local normal-displacement evidence.

The alignment visualizations show the corresponding support trade-off. The
$H/2$ response is highly local and comparatively fragmented under weak photon
evidence. The intermediate $H/4$ and $H/8$ responses more consistently follow
object boundaries and informative internal structure. At $H/16$, the response
is spatially broader and mixes nearby structures, consistent with excessive
coarsening. These panels are qualitative; the discussion relies on spatial
localization rather than absolute color magnitude across scales. The paired
correlation and enrichment analyses below provide the quantitative evidence.

\subsection{Within-Pair Deciles, Empty Bins, and Inference}
\label{sec:supp_deciles}

For each scene, neighbor pair, scale, and diagnostic map, decile boundaries are
computed from that pair's finite native-grid values. If repeated values cause
a quantile interval to contain no pixels, that pair--decile entry is marked
missing rather than replaced by zero. Pair-level decile means are first
averaged over the available neighbor pairs within a scene. If a scene has no
valid pair for one bin, that scene is omitted for that bin only. Cross-scene
means and confidence intervals then resample the 31 scenes with replacement
$20{,}000$ times. Pixels and temporal pairs are never treated as independent
bootstrap units. The spatial-permutation control shuffles $\Dal$ within each
pair before decile assignment, preserving its marginal distribution while
destroying correspondence with the offset tensor. For rank association, a Spearman coefficient is computed within each pair,
then averaged across the ten pairs within scene. The reported values are the mean of the 31 scene statistics; intervals are percentile scene-bootstrap
intervals. Comparisons between maps are paired within scene before resampling.

\subsection{Allocation Across Alignment Supports}
\label{sec:supp_allocation}

Table~\ref{tab:complete_decile_enrichment} reports the complete
within-pair offset-energy enrichment curves. Concentration increases
toward high-$\Dal$ regions and is strongest at the intermediate
$H/4$--$H/8$ scales. The SPyNet-guided $H/2$ pathway is less selective
than direct $H/2$ deformable alignment, consistent with a flatter
allocation after committing the measurements to one dense flow field.

Table~\ref{tab:supp_offset_corr} lists the spatial-correlation controls. Relative to gradient energy, full $\Dal$ increases mean correlation by
$+0.0730$; the 95\% CI is $[+0.0313,+0.1219]$. Relative to $c^2$, the
increase is $+0.0451$, with CI $[+0.0031,+0.0928]$. Relative to geometry
alone, adding the exact finite-$B$ photon factor changes correlation by
$+0.0139$. Its CI, $[-0.0049,+0.0352]$, includes zero. Thus motion geometry and
relative contrast account for most of the spatial ordering at this operating
point; the full diagnostic remains strongest among the tested controls. Using
GMFlow~\cite{xu2022gmflow} rather than RAFT as the clean-input displacement reference changes
the mean correlation from $0.4802$ to $0.4830$ (both evaluated
with the same frozen DCN offsets).

\subsection{Finite-$B$ Factor Control}
\label{sec:supp_finiteb}
At $H/8$, geometry alone gives highest-decile enrichment of
$2.6988\times$, while full $\Dal$ gives $2.8220\times$. The paired increase
is $+0.1233\times$; its 95\% CI is
$[+0.0605,+0.1982]\times$. Unlike the small
rank-correlation increment, this interval excludes zero: the finite-$B$ factor
does not materially reorder most pixels at $B=7$, $3.25$ PPP, but it sharpens
allocation within the highest-evidence tail. This distinction is consistent
with the main paper's interpretation: finite $B$ is essential for absolute
precision and saturation turnover, while spatial ranking at the nominal point
is dominated by motion geometry, contrast, and exposure.

\subsection{Scene-Level Motion and Alignment Gain}
\label{sec:supp_scene_gain}
For scene $s$, define $\Delta\mathrm{PSNR}_s$ as the equal-scene PSNR of
direct $H/8$ alignment minus the no-alignment model. For this secondary
scene-level summary, we use the Poisson-limit proxy
$c^2d_n^2\lambda$, obtained by replacing the exact finite-$B$ factor
$\kappa(\lambda,B)$ with $\lambda$. Two summaries are formed from this
clean-reference diagnostic: (i) $f_s$, the fraction of pixels above a fixed
global 90th-percentile threshold, and (ii) $q_s$, the scene mean. Across 31 scenes (Table~\ref{tab:supp_scene_gain}), $f_s$ has Spearman $\rho=0.446$, two-sided
$p=0.012$, and 95\% scene-bootstrap CI $[0.11,0.71]$ with alignment gain. The
mean statistic gives $\rho=0.301$, $p=0.100$, and CI $[-0.06,0.61]$.

\begin{table}[ht]
\centering
\small
\begin{tabularx}{\columnwidth}{@{}Yccc@{}}
\toprule
Scene statistic & $\rho$ & $p$ & 95\% CI \\
\midrule
Observable-motion prevalence $f_s$
& \textbf{0.446} & \textbf{0.012} & \textbf{[0.11, 0.71]} \\
Mean observable-motion score $q_s$
& 0.301 & 0.100 & [$-0.06$, 0.61] \\
\bottomrule
\end{tabularx}
\caption{Scene-level association with alignment gain.
Association between the clean-reference observable-motion summaries and
the equal-scene PSNR improvement of $H/8$ alignment over no alignment,
evaluated across 31 scenes.}
\label{tab:supp_scene_gain}
\end{table}

The association links the local diagnostic to restoration value: scenes with a
larger spatial extent of reliable moving structure tend to benefit more from
the alignment stage. It remains associative and reference conditioned. The
clean flow, clean photon field, and global threshold are unavailable during
inference, and the sample size is 31 scenes.

\end{document}